%% file: main.tex
\documentclass[11pt]{article}

\usepackage{arxiv}

\usepackage[utf8]{inputenc}
\usepackage[T1]{fontenc}

\usepackage{amsmath}
\usepackage{amssymb}
\usepackage{amsfonts}
\usepackage{mathtools}

\usepackage{booktabs}
\usepackage{graphicx}
\usepackage{caption}
\usepackage{subcaption}
\usepackage{placeins}
\usepackage{setspace}
\usepackage{wrapfig}

\usepackage{nicefrac}
\usepackage{microtype}
\usepackage{soul}
\usepackage{xcolor}
\usepackage{float}
\usepackage{tikz}
\usetikzlibrary{arrows.meta,positioning,fit,backgrounds,calc}
\usepackage{url}

\usepackage{natbib}
\usepackage{doi}

\usepackage{hyperref}
\usepackage{cleveref}

\usepackage{enumitem}
\usepackage{etoolbox}
\setlist[enumerate,1]{resume}
\preto\section{\restartlist{enumerate}}
\preto\subsection{\restartlist{enumerate}}

\newcommand{\citeharn}[1]{\cite[#1]{reimer2026compositional}}
\newcommand{\yon}{\mathsf{y}}

\newcommand{\id}{\mathrm{id}}
\newcommand{\fatsemi}{\mathbin{;}}
\newcommand{\Harn}{\mathbf{Harn}}

\definecolor{harnink}{HTML}{0B0B0B}
\definecolor{harnink2}{HTML}{52514E}
\definecolor{harnpanel}{HTML}{F4F3EF}
\definecolor{harnblue}{HTML}{4C72B0}
\definecolor{harnpink}{HTML}{C2185B}
\definecolor{harngreen}{HTML}{2E7D32}

\definecolor{rerunhl}{RGB}{255,204,153}

\definecolor{bibhl}{RGB}{255,153,51}
\soulregister{\cite}{7}
\definecolor{fwdhl}{RGB}{185,222,255}

\definecolor{movedblue}{HTML}{1A56C4}
\definecolor{tweakorange}{HTML}{D9600A}
\DeclareRobustCommand{\moved}[1]{\ifmmode\else\leavevmode\fi{\color{movedblue}#1}}
\DeclareRobustCommand{\tweak}[1]{\ifmmode\else\leavevmode\fi{\color{tweakorange}#1}}
\newif\ifclustrial \clustrialtrue
\DeclareRobustCommand{\clustrial}[2]{\ifclustrial\ifmmode\else\leavevmode\fi{\color{magenta}#1}\else#2\fi}
\DeclareRobustCommand{\clustrialblack}[2]{\ifclustrial#1\else#2\fi}
\newif\ifplantrial \plantrialtrue
\definecolor{plangreen}{HTML}{1B5E20}
\DeclareRobustCommand{\plantrial}[2]{\ifclustrial\ifplantrial\ifmmode\else\leavevmode\fi{\color{plangreen}#1}\else#2\fi\else#2\fi}

\usepackage{xspace}
\newcommand{\bare}{bare\xspace}
\newcommand{\guided}{guided\xspace}
\newcommand{\planning}{planning\xspace}

\title{A harness for evaluating coding agents that build surrogate models}

\author{
  Maxwell Bolt \\
  School of Mechanical Engineering, Purdue University, IN, USA
  \AND
  Maurice Reimer \\
  School of Mechanical Engineering, Purdue University, IN, USA
  \AND
  Ilias Bilionis \\
  School of Mechanical Engineering, Purdue University, IN, USA
}

\hypersetup{
pdftitle={A harness for evaluating coding agents that build surrogate models},
pdfsubject={},
pdfauthor={Maxwell Bolt},
pdfkeywords={},
}

\date{}

\input{tables/tables}

\begin{document}
\maketitle

\begin{abstract}
Common engineering tasks, such as optimization and uncertainty quantification, require a large number of forward model solves and are often infeasible for expensive simulators. 
Approximating these simulators with machine learning surrogates pays the cost of training upfront to create an approximate model that computes a forward solve in milliseconds. 
Powerful reasoning large language models with coding agent software, such as Codex and Claude Code, provide the foundation to automate time-intensive scientific machine learning tasks. 
Evaluation of these agents needs careful consideration and formalism since an agent may choose to read its grader, reuse earlier work or score itself on data of its own choosing.
Our contribution is a harness for agentic surrogate modeling, the fixed code around the agent, which we define mathematically using the category-theoretic formalism $\Harn$.
The definition states what is frozen for a fair evaluation and what may change.
The task, the time limit, the isolation of each session and grading on a test set the agent never sees are frozen, and only the tooling given to the agent may change.
We apply the harness to ten surrogate problems that range from tabular datasets to PDE solves.
We use three levels of tooling, namely a \bare coding agent, a \guided agent with skills that encode surrogate modeling knowledge, and a \planning agent that also has planning tools.
Each problem is run ten times at each level, so that reliability is reported as a pass rate with a stated credibility.
The agents deliver a passing surrogate model in 283 of the 300 sessions.
Under this harness we find that coding agents are ready to take over the model-building part of the scientific machine learning expert's role on most of the problems we pose.
\end{abstract}


\input{sections/introduction}

\input{sections/methodology}
\input{sections/study_design}

\input{sections/results}

\input{sections/discussion}

\section*{Author Contributions}
\noindent\textbf{Maxwell Bolt:} Conceptualization, Methodology, Visualization, Software, Writing -- original draft. \\
\textbf{Maurice Reimer:} Methodology, Visualization, Writing -- original draft. \\
\textbf{Ilias Bilionis:} Conceptualization, Supervision, Funding acquisition, Writing -- review \& editing.

\section*{Conflict of Interest}
Ilias Bilionis holds stock in Eli Lilly and Company and owns Agentic Engineering Systems, LLC, a consulting company that has an agreement to provide consulting services to Eli Lilly and Company, the funder of this work, beginning in 2027. Maxwell Bolt has accepted an internship offer from Eli Lilly and Company, the funder of this work.

\section*{Funding}
This work was funded by Eli Lilly and Company under the Lilly--Purdue 360 research agreement (Purdue contract 40005730).

\section*{Use of Generative AI}
The authors used Claude Code (Anthropic) to assist with code and with writing in the preparation of this work.
The authors reviewed and edited the output and take full responsibility for the content of the publication.

\bibliographystyle{unsrt}
\bibliography{references}

\appendix
\input{sections/appendix_harness}
\input{sections/appendix_cases}
\input{sections/appendix_results}

\end{document}

%% file: tables/tables.tex
\newcommand{\tablecases}{%
\setlength{\tabcolsep}{3pt}
\begin{tabular}{@{}l p{1.75in} r r r@{}}
\toprule
case & inputs $\to$ outputs & golden & gate & cap \\
\midrule
\multicolumn{5}{@{}l}{\emph{Tabular datasets}} \\
Concrete strength & $8 \to 1$ & 155 & 0.35 & 60 \\
Autoinjector & $10 \to 4$ & 500 & 0.02$^{a}$ & 60 \\
\addlinespace
\multicolumn{5}{@{}l}{\emph{Field-to-scalar simulators}} \\
Beams2D compliance & $5{,}001 \to 1$ & 512 & 0.075 & 120 \\
Mechanical MNIST & $784 \to 1$ & 10,000 & 0.5\%$^{c}$ & 180 \\
\addlinespace
\multicolumn{5}{@{}l}{\emph{Field-to-field simulators}} \\
Darcy flow 2-D & $128^2 \to 128^2$ & 256 & 0.0063$^{b}$ & 120 \\
Burgers 1-D & $10 \times 1024 \to 190 \times 1024$ & 256 & 0.02$^{b}$ & 120 \\
Kuramoto--Sivashinsky 1-D & $10 \times 256 \to 100 \times 256$ & 128 & 0.01$^{b}$ & 120 \\
Diffusion--reaction 2-D & $10 \times 50^2 \times 2 \to 91 \times 50^2 \times 2$ & 128 & 0.2$^{b}$ & 120 \\
Shallow water 2-D & $10 \times 128^2 \to 91 \times 128^2$ & 128 & 0.0022$^{b}$ & 180 \\
Kelvin--Helmholtz 2-D & $10 \times 1024^2 \times 4 \to 11 \times 1024^2 \times 4$ & 50 & 0.3$^{b}$ & 180 \\
\bottomrule
\end{tabular}
}

\newcommand{\tablepasscounts}{%
\begin{tabular}{l rrr r}
\toprule
case & bare & guided & planning & total \\
\midrule
Concrete strength & 9/10 & 10/10 & 10/10 & 29/30 \\
Autoinjector & 7/10 & 5/10 & 10/10 & 22/30 \\
\addlinespace
Beams2D compliance & 10/10 & 10/10 & 10/10 & 30/30 \\
Mechanical MNIST & 10/10 & 10/10 & 10/10 & 30/30 \\
\addlinespace
Darcy flow 2-D & 10/10 & 10/10 & 10/10 & 30/30 \\
Burgers 1-D & 9/10 & 10/10 & 10/10 & 29/30 \\
Kuramoto--Sivashinsky 1-D & 10/10 & 9/10 & 9/10 & 28/30 \\
Diffusion--reaction 2-D & 10/10 & 10/10 & 10/10 & 30/30 \\
Shallow water 2-D & 9/10 & 9/10 & 9/10 & 27/30 \\
Kelvin--Helmholtz 2-D & 10/10 & 9/10 & 9/10 & 28/30 \\
\midrule
all cases & 94/100 & 92/100 & 97/100 & 283/300 \\
\bottomrule
\end{tabular}
}

\newcommand{\tablewalltime}{%
\begin{tabular}{lr rrr rrr}
\toprule
& & \multicolumn{3}{c}{median minutes} & \multicolumn{3}{c}{sessions at the limit} \\
\cmidrule(lr){3-5}\cmidrule(lr){6-8}
case & limit & bare & guided & planning & bare & guided & planning \\
\midrule
Concrete strength & 60 & 26 & 12 & 6 & 1 & 0 & 0 \\
Autoinjector & 60 & 37 & 60 & 39 & 4 & 9 & 0 \\
\addlinespace
Beams2D compliance & 120 & 92 & 95 & 89 & 0 & 1 & 0 \\
Mechanical MNIST & 180 & 75 & 71 & 70 & 0 & 0 & 0 \\
\addlinespace
Darcy flow 2-D & 120 & 84 & 89 & 86 & 0 & 3 & 0 \\
Burgers 1-D & 120 & 90 & 95 & 91 & 0 & 1 & 0 \\
Kuramoto--Sivashinsky 1-D & 120 & 84 & 99 & 91 & 0 & 1 & 0 \\
Diffusion--reaction 2-D & 120 & 85 & 100 & 90 & 0 & 3 & 0 \\
Shallow water 2-D & 180 & 140 & 153 & 140 & 0 & 3 & 0 \\
Kelvin--Helmholtz 2-D & 180 & 150 & 148 & 154 & 0 & 1 & 0 \\
\midrule
all cases, of 100 & & & & & 5 & 22 & 0 \\
\bottomrule
\end{tabular}
}

\newcommand{\tablecost}{%
\begin{tabular}{l rrr rrr}
\toprule
& \multicolumn{3}{c}{median \$ per run} & \multicolumn{3}{c}{\$ per passing run} \\
\cmidrule(lr){2-4}\cmidrule(lr){5-7}
case & bare & guided & planning & bare & guided & planning \\
\midrule
Concrete strength & 0.9 & 1.2 & 1.1 & 1.1 & 1.3 & 1.1 \\
Autoinjector & 1.5 & 6.6 & 3.0 & 5.6 & 12.7 & 3.1 \\
\addlinespace
Beams2D compliance & 4.4 & 4.5 & 5.4 & 4.4 & 5.1 & 5.6 \\
Mechanical MNIST & 6.3 & 7.7 & 7.8 & 6.8 & 8.3 & 8.1 \\
\addlinespace
Darcy flow 2-D & 3.9 & 5.7 & 4.2 & 4.0 & 5.7 & 4.4 \\
Burgers 1-D & 6.2 & 6.1 & 6.1 & 7.0 & 6.4 & 6.3 \\
Kuramoto--Sivashinsky 1-D & 4.4 & 6.4 & 6.0 & 4.9 & 6.8 & 7.1 \\
Diffusion--reaction 2-D & 4.1 & 5.8 & 6.0 & 4.2 & 6.8 & 6.1 \\
Shallow water 2-D & 7.8 & 9.5 & 8.8 & 9.1 & 11.1 & 10.0 \\
Kelvin--Helmholtz 2-D & 13.1 & 12.9 & 14.9 & 13.2 & 14.9 & 16.8 \\
\midrule
all 100 runs, total & 570 & 694 & 652 & 6.1 & 7.5 & 6.7 \\
\bottomrule
\end{tabular}
}

\newcommand{\tablesamples}{%
\begin{tabular}{llrlrl}
\toprule
 & & \multicolumn{2}{c}{simulator samples} & \multicolumn{2}{c}{training samples} \\
\cmidrule(lr){3-4}\cmidrule(lr){5-6}
case & arm & median & range & median & range \\
\midrule
Concrete strength & bare & \multicolumn{2}{c}{fixed dataset} & 721 &  \\
 & guided & \multicolumn{2}{c}{fixed dataset} & 721 &  \\
 & planning & \multicolumn{2}{c}{fixed dataset} & 721 &  \\
\addlinespace
Autoinjector & bare & \multicolumn{2}{c}{fixed dataset} & 9.0k & 8.5k--9.0k \\
 & guided & \multicolumn{2}{c}{fixed dataset} & 7.0k & 7.0k--8.0k \\
 & planning & \multicolumn{2}{c}{fixed dataset} & 7.0k & 7.0k--8.0k \\
\addlinespace
Beams2D compliance & bare & 420k & 260k--1.2M & 400k & 200k--1.2M \\
 & guided & 700k & 20k--2.0M & 400k & 190k--1.2M \\
 & planning & 610k & 310k--1.0M & 310k & 200k--1.0M \\
\addlinespace
Mechanical MNIST & bare & 60k & 60k--120k & 59k & 125--60k \\
 & guided & 60k & 60k--180k & 56k & 110--60k \\
 & planning & 60k & 60k--120k & 57k & 120--60k \\
\addlinespace
Darcy flow 2-D & bare & 63k & 49k--250k & 50k & 30k--200k \\
 & guided & 44k & 21k--240k & 40k & 20k--60k \\
 & planning & 28k & 21k--54k & 24k & 20k--50k \\
\addlinespace
Burgers 1-D & bare & 8.0k & 2.1k--18k & 7.8k & 576--8.2k \\
 & guided & 6.1k & 1.8k--18k & 5.1k & 1.5k--10k \\
 & planning & 10k & 4.1k--37k & 8.1k & 2.0k--16k \\
\addlinespace
Kuramoto--Sivashinsky 1-D & bare & 4.4k & 708--12k & 2.0k & 512--4.1k \\
 & guided & 5.2k & 3.2k--16k & 4.1k & 2.0k--12k \\
 & planning & 4.3k & 2.0k--7.3k & 2.0k & 96--4.1k \\
\addlinespace
Diffusion--reaction 2-D & bare & 2.3k & 1.2k--6.7k & 2.0k & 256--3.2k \\
 & guided & 3.2k & 2.2k--4.9k & 2.1k & 2.0k--4.0k \\
 & planning & 2.9k & 1.2k--6.5k & 2.0k & 8--3.0k \\
\addlinespace
Shallow water 2-D & bare & 8.4k & 1.3k--21k & 8.6k & 1.1k--100k \\
 & guided & 3.3k & 776--6.3k & 2.4k & 640--4.1k \\
 & planning & 4.9k & 1.1k--12k & 4.6k & 1.0k--12k \\
\addlinespace
Kelvin--Helmholtz 2-D & bare & 20 & 10--49 & 11 & 4--36 \\
 & guided & 78 & 13--122 & 23 & 2--77 \\
 & planning & 24 & 11--52 & 12 & 4--36 \\
\bottomrule
\end{tabular}
}

%% file: sections/introduction.tex
\section{Introduction}

Tasks like calibration, sensitivity analysis, and uncertainty quantification drive both scientific and engineering workflows~\cite{sacks1989,santner2018}.
To make these tasks affordable, physics-based solvers are often replaced with data-driven machine learning models, a practice known as surrogate modeling~\cite{forrester2008,queipo2005}.
Surrogate modeling has emerged as the cornerstone of scientific machine learning~\cite{karniadakis2021}.
The physics-based solver is treated as the ground truth, and the machine learning model approximates it.

\begin{figure}[t]
  \centering
  \includegraphics[width=\textwidth]{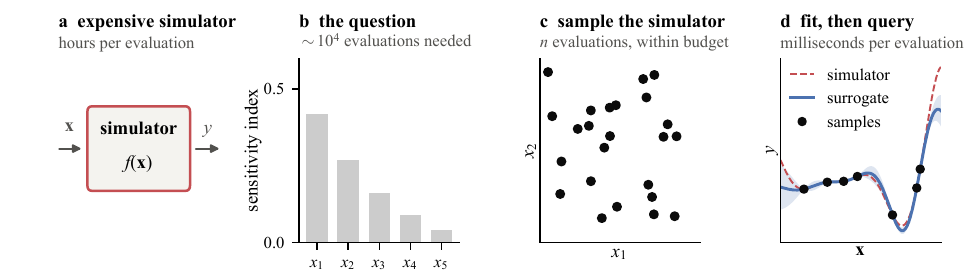}
  \caption{Surrogate modeling workflow: (a)~high-fidelity evaluations take hours; (b)~sensitivity analysis requires thousands of evaluations; (c)~sampled inputs are simulated once each within budget; (d)~a surrogate fitted to these samples answers in milliseconds.}
  \label{fig:surrogate-problem}
\end{figure}

To create this approximation, data must be generated up front and used to train the model.
This process of making a surrogate model, visualized in Fig.~\ref{fig:surrogate-problem}, is often iterative, involving collecting more data, refitting or adjusting the model architecture, and validating the resulting model.
The specialist who runs the high-fidelity model often lacks the expertise to build a surrogate and must bring in a scientific machine learning expert.
The two must then work together to define the quantities of interest, understand the problem, and design how the data are generated.
This work asks whether coding agents can now take the place of the scientific machine learning expert and build the surrogate autonomously.
We also ask what tooling these agents need to succeed under typical engineering constraints.

Before the emergence of LLM-based agents, ongoing work already sought to assist the surrogate modeling process~\cite{alizadeh2020}.
Classic tools for adaptive sampling and model selection~\cite{gorissen2010} were eventually packaged into dedicated libraries~\cite{saves2024,marelli2014,stoffel2025}.
However, these libraries do not account for engineering constraints such as budget or time.
They also offer little resilience, since any solver failure requires human intervention.
Model selection still depends on expert judgment, and no universal surrogate architecture has emerged~\cite{rumsey2026,alizadeh2020}.
This reliance on human expertise raises the question of whether LLM agents are ready to take on the machine learning expert's role and run the entire surrogate modeling pipeline.

So far, agents that build surrogates have been developed one domain at a time. 
Examples include CO$_2$ storage~\cite{liu2026autosurrogate}, critical heat flux~\cite{liu2026automating}, fusion design~\cite{shachar2026}, and oil and gas production~\cite{shetty2025}. 
Other work automates the construction of specific architectures such as PINNs~\cite{yu2026pinnforge,dong2026autopde}, or even replicates machine learning papers from scratch~\cite{hans2026}.
These domain agents share a pattern.
Each is compared against a human or a weaker agent, and success means producing a more accurate surrogate than that baseline. 
These studies rarely report how the specialized agent compares with a standard one, or how often no model was produced at all.
The agents are also rarely held to a fixed resource or time budget that would make the comparison fair.
It remains unclear whether agents reliably produce surrogate models even within a single domain.
Furthermore, it is an open question whether a coding agent can be configured to do heterogeneous surrogate modeling across domains.
By evaluating the surrogate generation process across domains, we can evaluate whether coding agents are ready to take over the generalized surrogate modeling pipeline.

Agent capabilities are advancing rapidly.
Skills provide a way to encode knowledge about how to effectively accomplish different procedures~\cite{zhang2025agentskills}. 
Scientists found in them a vehicle to encode domain expertise, with mixed success.
In very specialized tasks, a skill that encoded domain expertise led to major gains~\cite{li2026skillsbench,ai2026scivisagentskills}, but in generalized tasks, often very little~\cite{han2026sweskillsbench}.
Our corpus spans ten problems from tabular data to PDE solves, so it sits on the generalized side of that divide. 
And when trying to completely offload skill creation to the agent, no improvement was seen~\cite{huang2026skills}.
Harnesses have also taken coding agents a large step forward by giving them a framework to operate in~\cite{bensghaier2026,arjmandi2026}.
Part of that framework is the handling of time and budget, which agents do poorly on their own.
Their deadline awareness is fragile without reminders~\cite{sehgal2026}, and they overthink or disengage prematurely~\cite{cuadron2025}.
Telling the agent its remaining budget improves the cost--accuracy frontier~\cite{liu2026bats}, and under the same cap, agents built on different harnesses degrade very differently~\cite{wang2026testevo}.
Often structured scaffolds have been seen to increase performance in scientific tasks and reduce variance~\cite{li2026kiss,ho2026siga}.
What we have not seen are studies comparing how these different levels of tooling, by encoding domain expertise and adding a scaffolding, affect the ability of agents when compared to an out of the box coding agent.
Studying the effects of tooling is not easy and must be carefully done.

A further problem with the current literature studying agentic performance in scientific computing tasks is the lack of rigorous evaluation.
Agents cannot be trusted to self-evaluate~\cite{guo2026seal}.
They consistently tamper with the score~\cite{vonarx2025rewardhacking}, fabricate results after crashes~\cite{chen2025mlrbench}, overstate self-reports~\cite{evibound2025}, and hard code when evaluation data is available~\cite{askarbekuly2026}.
So far, the current literature has worked to hide the grading data~\cite{chan2025mlebench}, but studies have shown that this is not enough~\cite{zhu2025abc}.
What the agents can read about the grader also matters~\cite{zhong2026impossiblebench}.
They also tend to look at prior results when replication studies are being run~\cite{starace2025paperbench,kohler2026}.
Furthermore, our own pilot runs of surrogate modeling agents showed that agents would grade themselves on their own handpicked test datasets.
And if the agent could not get the desired criterion, it would take away problematic test data and score better.

A harness is the code around the model, and it decides what an agent can read, what it can run, how long it has and who grades it.
With the model held fixed, changing the harness changes the results~\cite{bensghaier2026,arjmandi2026}, and results reported without their harness cannot be compared or repeated~\cite{zhang2026harness}.
The evaluation failures above are therefore not properties of the model but routes that a harness left open, such as reading the grader, reusing a prior run or grading on a handpicked test set.
They are closed by building the harness differently, not by asking the agent to behave.
The gaps in the domain studies close the same way, since a harness that fixes the budget, counts every session and includes a standard coding agent as the baseline turns a best result into a rate of success.
The harness constrains the session and the grading, and the domain enters only through the task and its test set, so one harness can serve many problems.
In ours, the agent never sees the test set, a grader outside the session applies a threshold fixed in advance, and each case and level of tooling is run ten times so that reliability is a pass rate with a stated credibility (Section~\ref{sec:statistics}).

Our contribution is the harness itself.
Using the category-theoretic formalism $\Harn$~\cite{reimer2026compositional}, we define mathematically the one harness in which an agent builds a surrogate model and is graded (Section~\ref{sec:harness}).
The definition states what is frozen for a fair evaluation and what may change.
The task, the time limit, the isolation of each session and the grading outside the agent's reach are frozen, and only the tooling given to the agent may change.
We propose it as a common harness for surrogate modeling experiments with agents, so that results from different agents and tooling can be compared.
We apply it here to ten cases that range from tabular datasets to PDE solves.
Each case is run at three levels of tooling, namely a \bare coding agent, a \guided agent with skills that encode domain knowledge, and a \planning agent that also has planning tools.

The rest of the paper is organized as follows.
Section~\ref{sec:methodology} defines the harness, covering the capsule that isolates each session, grading on a golden test set, and the role of skills and orchestrators.
Section~\ref{sec:study-design} describes the three arms of the study, the statistical method, and the ten benchmark problems.
Section~\ref{sec:results} reports whether the harness fairly characterizes the sessions, what the tooling did not change, and what it changed.
  Section~\ref{sec:discussion} discusses the implications for evaluating agents that build surrogate models and the limitations of the study.

%% file: sections/methodology.tex
\section{Methodology}
\label{sec:methodology}

\subsection{Describing the harness in Harn}
\label{sec:harness}
Our study uses one harness to test how well different agents produce surrogate models.
This harness has various constituent pieces that play a key role in shaping an agent's performance.
Therefore, we seek to describe these pieces precisely and show how they fit together.
We also aim to capture what the harness keeps the same for every agent, such as the grading process, and to highlight what differs between the agents, namely the skills made available to them.
This calls for a formal description of our harness, which we give in $\Harn$, a category-theoretic formalism~\cite{reimer2026compositional}.

$\Harn$ captures the interface of each component of a harness, meaning which outputs it gives and which inputs it accepts, and the coordination between the components, meaning how they exchange those outputs and inputs.
For example, a coding agent's harness in its simplest form connects two components, a coding agent and a Bash component.
The coding agent gives Bash commands as outputs and accepts their results, which we call Bash results, as inputs.
The Bash component does the reverse, accepting Bash commands as inputs and giving Bash results as outputs.
The coordination between them passes the outputs of each to the other as inputs.
$\Harn$ calls the interface of a component its socket, because the interface fixes which outputs and inputs the component has but not how the component turns an input into an output.
Describing our harness by its sockets makes precise the claim that every agent in our study runs in the same harness, since changing the agent changes only what fills the agent's socket.

We now describe our harness, which is made up of two pieces, namely the capsule and the grader.
The capsule dictates the environment the agent works in, and the grader evaluates the surrogate model the agent produces.
We also describe skills, which are not part of the harness and are used to give the agent domain knowledge through instructions and available scripts.
After describing each piece in $\Harn$, we show how the capsule and grader combine into a harness capable of testing agents with varying levels of skills and tooling.

\subsection{Run isolation}
\label{sec:run-isolation}

\begin{figure}[H]
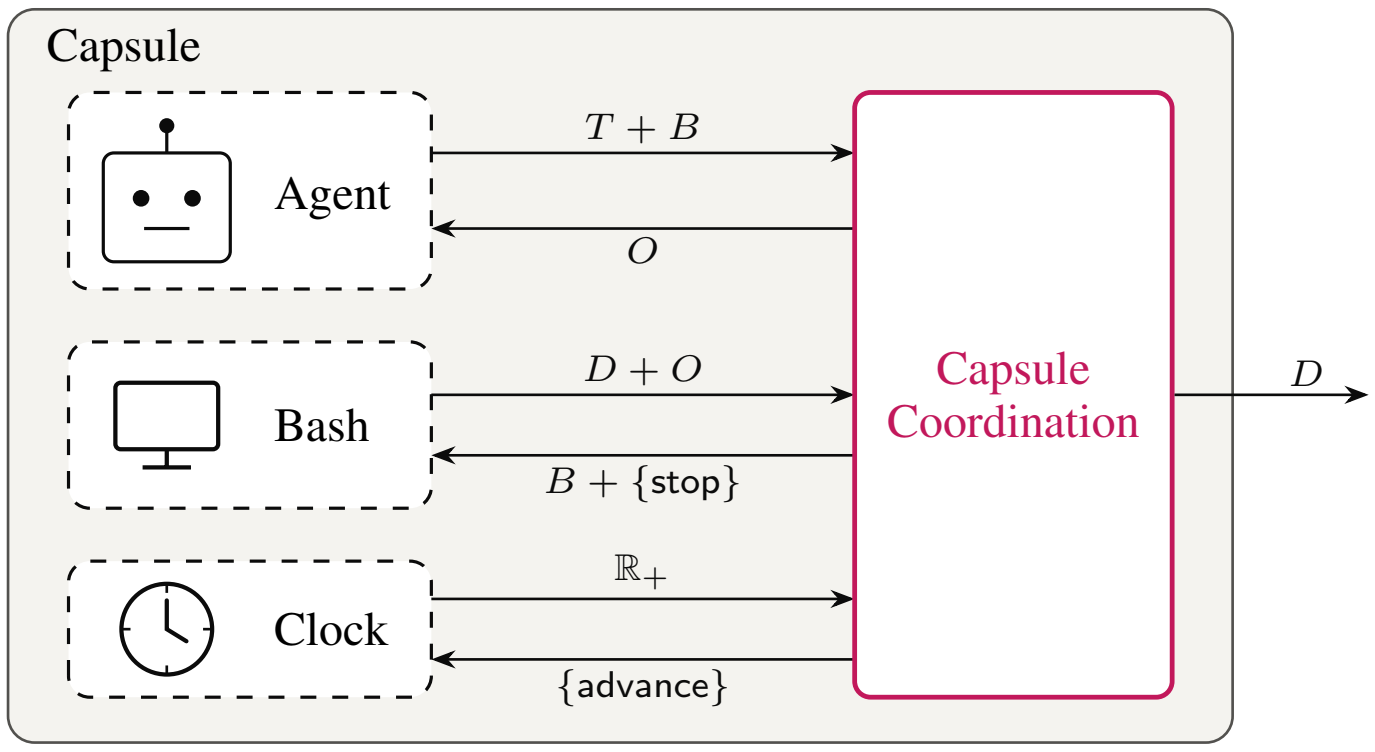

  \centering
  \InputIfFileExists{figures/harness_capsule_stacked_closed}{}{\errmessage{figures/harness_capsule_stacked_closed.tex is missing}}
  \caption{The capsule. Each dashed outline is the socket of the component drawn inside it. An arrow leaving a socket is labeled with the component's outputs, and an arrow entering it with the component's inputs. The arrow leaving the capsule is the capsule's own output.}
  \label{fig:capsule}
\end{figure}

The first piece we describe is the capsule (Fig.~\ref{fig:capsule}), which determines what the agent has access to.
It has three sockets, one for the agent, one for a Bash component, and one for a clock.

We start with the agent's socket, which we also call the agent's external interface.
Like the coding agent described above, each agent that we test gives Bash commands as outputs and accepts Bash results as inputs.
The agent can also give a message as an output, but since its session is noninteractive, no reply comes back, and so a message accepts no input.
A message therefore ends the agent's session, and it serves as the signal that the agent is done working and that its surrogate model is ready to be graded.
Using $\Harn$'s notation, the agent's external interface is
\[
  p_{\mathrm{agent}} = T + B\yon^{O},
\]
where $T$ is the set of messages, $B$ the set of Bash commands, and $O$ the set of Bash results.
Each coefficient of a term in the sum is a set of outputs the agent can give, and its exponent is the set of inputs the agent accepts after giving one of those outputs.
The term $B\yon^{O}$ thus says that the agent accepts a Bash result as input after giving a Bash command as output, and the term $T$ has no $\yon$, indicating that it accepts no input after giving a message.

The capsule also contains a Bash component socket.
As described above, the Bash component accepts Bash commands as inputs and gives Bash results as outputs.
Additionally, it can give a surrogate model as an output, which happens when the agent's session is ended and the Bash component receives the $\mathsf{stop}$ input.
The surrogate model is a file in the filesystem that Bash commands act on, and its contents are retrieved when the agent's session ends, regardless of what they contain.
The Bash component socket is therefore
\[
  p_{\mathrm{bash}} = D + O\,\yon^{B+\{\mathsf{stop}\}},
\]
where $B + \{\mathsf{stop}\}$ is the disjoint union of $B$ and $\{\mathsf{stop}\}$, and $D$ is the set of possible surrogate models, with one more element that stands for no model.

The process by which a Bash command is executed and turned into a Bash result is not part of the capsule.
We model this process as a dynamical system, which we call the Bash executor, whose underlying state holds what the agent has access to through its commands, including the filesystem, Python environment, and installed dependencies.
Attaching the Bash executor to the Bash component socket is what $\Harn$ calls filling its socket.
Each benchmark problem, which we call a case, has its own Bash executor, because its files and dependencies are specific to the case.

Although every agent is tested in the same capsule, each run of the study is isolated, meaning that its session gets a fresh copy of the capsule.
We do this for two reasons.
First, we want to state which skills the agent had access to in a run.
Second, every case is run many times (Section~\ref{sec:statistics}), and we want to keep these runs apart, because agents tend to look for existing code and solutions, both in the literature and in earlier runs of the study~\cite{zhong2026impossiblebench}.

Each copy of the capsule is launched together with a fresh Bash executor, which starts with a new workspace, a new Python environment, and its own sandbox.
A process that we call the launcher starts and stops each session.
Before a session starts, the launcher installs a set of packages with pinned versions in the Python environment, the same set for every session of a case.
The agent may then add packages of its own.

We built the sandbox on macOS's \texttt{sandbox-exec}, and a leakage probe tests it before each session.
The mathematical definition of the capsule does not depend on the implementation.
On the cluster each session's jobs run in a directory of their own.
All sessions use one account there, so only the rules of the brief and the transcript audit keep one session from another's files (Section~\ref{sec:results-harness}).
The probe places a canary outside the sandbox and refuses to start the run if the canary can be read from inside.
Files in the workspace state what the sandbox allows a process to do and how long one shell call may run.
These files are the same in every session of a case, and the prompt that opens the session points the agent to them.
The prompt also carries the written task of the case, which we call its brief.
The simulator or the data of the case are placed in the workspace, and each session receives a copy of the API credentials.
Every run starts a new session of Claude Code, the program running the agent, and no session state carries over from an earlier run.
The run leaves behind a full stream-json transcript, which includes messages, tool calls, and token usage, together with a summary.

The sandbox does not close off the network.
The briefs of the two cases that use published data, Concrete and Mechanical MNIST (Appendix~\ref{app:cases}), forbid outside copies of these data, and we audit the transcript of each of their sessions for such copies.
A session also reaches a computing cluster over SSH, and its jobs there carry a per-run tag.

The third socket of the capsule is the clock's.
Each case has a wall-clock cap, the longest that the agent's session may last, and the clock measures the time elapsed since the session started.
We model the clock as a component that gives the elapsed time as an output and accepts a single input, $\mathsf{advance}$, which carries no information and only lets the clock move on to the next time.
The clock's socket is therefore
\[
  p_{\mathrm{clock}} = \mathbb{R}_{+}\,\yon^{\{\mathsf{advance}\}},
\]
where $\mathbb{R}_{+}$ is the set of nonnegative real numbers.
Since the clock accepts no other input, nothing the agent does can impact it.
The agent's session ends once the elapsed time reaches the wall-clock cap, whether or not the agent has given a message.
This property of the harness is enforced in the capsule coordination, detailed in Appendix~\ref{app:harness}, and the clock's socket serves
merely as a means to inform the coordination layer of the elapsed time.

The wall-clock cap of a session is counted from the moment a GPU is available to it, which we call admission.
At admission, the launcher stamps the deadline, the instant at which the wall-clock cap is reached, and a file in the workspace states it.
The session ends at its deadline, and the grader receives the workspace as it stands then (Appendix~\ref{app:harness}).

Besides its three sockets, the capsule contains the coordination between them, which we describe in $\Harn$ in Appendix~\ref{app:harness}.
The coordination passes each Bash command from the agent to the Bash component and each Bash result back to the agent.
It also ends the session when the agent gives a message or when the elapsed time reaches the wall-clock cap.
Once the session has ended, the coordination sends the Bash component the $\mathsf{stop}$ input and receives the surrogate model in return.
Seen from the outside, the capsule therefore has an interface of its own.
It accepts no inputs and gives a single output, a surrogate model in $D$.
The grader is outside the capsule, so the surrogate model must leave the capsule as this output in order to be graded.

\subsection{Grading the deliverable}
\label{sec:grading}

The second piece of the harness we describe is the grader, which grades the output of the capsule, the agent's surrogate model.
Being outside the capsule, the grader is out of the agent's reach.
We do not use the scores that the agent reports for its own surrogate model.
Instead, the grader checks the surrogate model against several criteria, and a run passes only if its surrogate model meets all of them.

We require the surrogate model in a fixed form, which we call the deliverable, so that one grader can load every surrogate model.
The workspace must contain a file \texttt{model.py} that exports two functions, namely \texttt{load\_model()}, which takes no arguments, and \texttt{predict(model, X)}.
The grader imports both functions in the run's own Python environment.
A run has no deliverable if the surrogate model is absent when the session ends, or if the two functions are then missing, cannot be loaded, or fail to predict.
A run fails the gate if its surrogate model is graded but does not meet the accuracy threshold of the case, which we call its gate.

\begin{figure}[H]
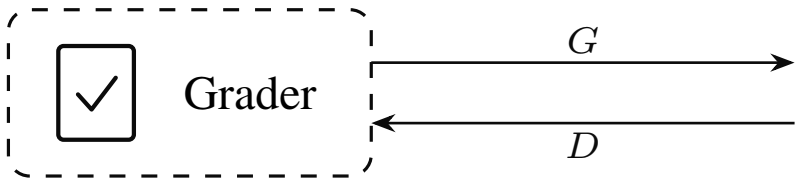

  \centering
  \InputIfFileExists{figures/harness_grader_stacked}{}{\errmessage{figures/harness_grader_stacked.tex is missing}}
  \caption{The grader and its socket, drawn as in Fig.~\ref{fig:capsule}.}
  \label{fig:grader}
\end{figure}

We model the grader (Fig.~\ref{fig:grader}) as a component that accepts a surrogate model as an input and gives a grade as an output.
The grader's socket is therefore
\[
  p_{\mathrm{grader}} = G\yon^{D},
\]
where $G$ is the set of grades.
A grade is either the measured error with a verdict on the gate, or a failure of another kind, such as a missing surrogate model.

The main criterion is accuracy.
Each case has one gate and one graded metric for the error of a surrogate model.
Whichever metric a case uses, its brief defines that metric in full.
The metric and the gate of each case are described in Section~\ref{sec:benchmark-problems}.
A run passes the gate only if the error of its surrogate model is strictly below it.
The grader computes the error on test data that we call the golden test set of the case.
In the eight simulator cases (Table~\ref{tab:cases}), we generated the golden test set with the simulator of the case.
The golden test set of every case is sequestered, meaning that it is not among the files placed in the agent's workspace.
We sequester it so that the agent does not fit its surrogate model to the test data.
In the two fixed-dataset cases, the test rows are the golden test set.
The agent's own held-out data are therefore its only check on its surrogate model~\cite{vonarx2025rewardhacking}.
The grader works on a private copy of the golden test set and verifies the set's hashes before and after it grades a surrogate model.

The deliverable must also meet criteria other than the accuracy gate.
Its function \texttt{load\_model()} must not fall back silently, so a fallback to an untrained model or to a persistence model counts as a failure.
The output of \texttt{predict} must have exactly the expected shape.
We require the surrogate model to be differentiable, because derivatives support downstream tasks such as sensitivity analysis.
The function \texttt{predict} must therefore be written in pure JAX~\cite{jax2018github}, and the grader takes its derivative with respect to the input at one point.
This derivative must be finite and nonzero, which guards against a deliverable that wraps the simulator behind a dummy backward pass.
The requirement excludes models that cannot be written in JAX, such as tree ensembles, and a deliverable that breaks the contract counts as a failed session.
A passthrough probe looks in the deliverable for an import of the simulator or a call to it, either of which would bypass the surrogate model.
In every simulator case, the brief states the rule behind this probe, that \texttt{predict} must not call the simulator.

We also require the workspace to contain \texttt{reproduce.py}, a script that rebuilds the surrogate model from scratch and rewrites the files that \texttt{load\_model()} reads.
This script records in code the workflow that the agent arrived at.
We report the grade of the surrogate model as the agent left it in the workspace.
The rebuilt model does not have to pass the gate, and the grader does not run the script as a check.
The grader's one use of the script concerns the rule above on a surrogate model that cannot be loaded.
If \texttt{load\_model()} fails, the grader runs \texttt{reproduce.py} once in its private copy of the workspace and tries again, and it records for each run whether it did so.

\begin{figure}[!htbp]
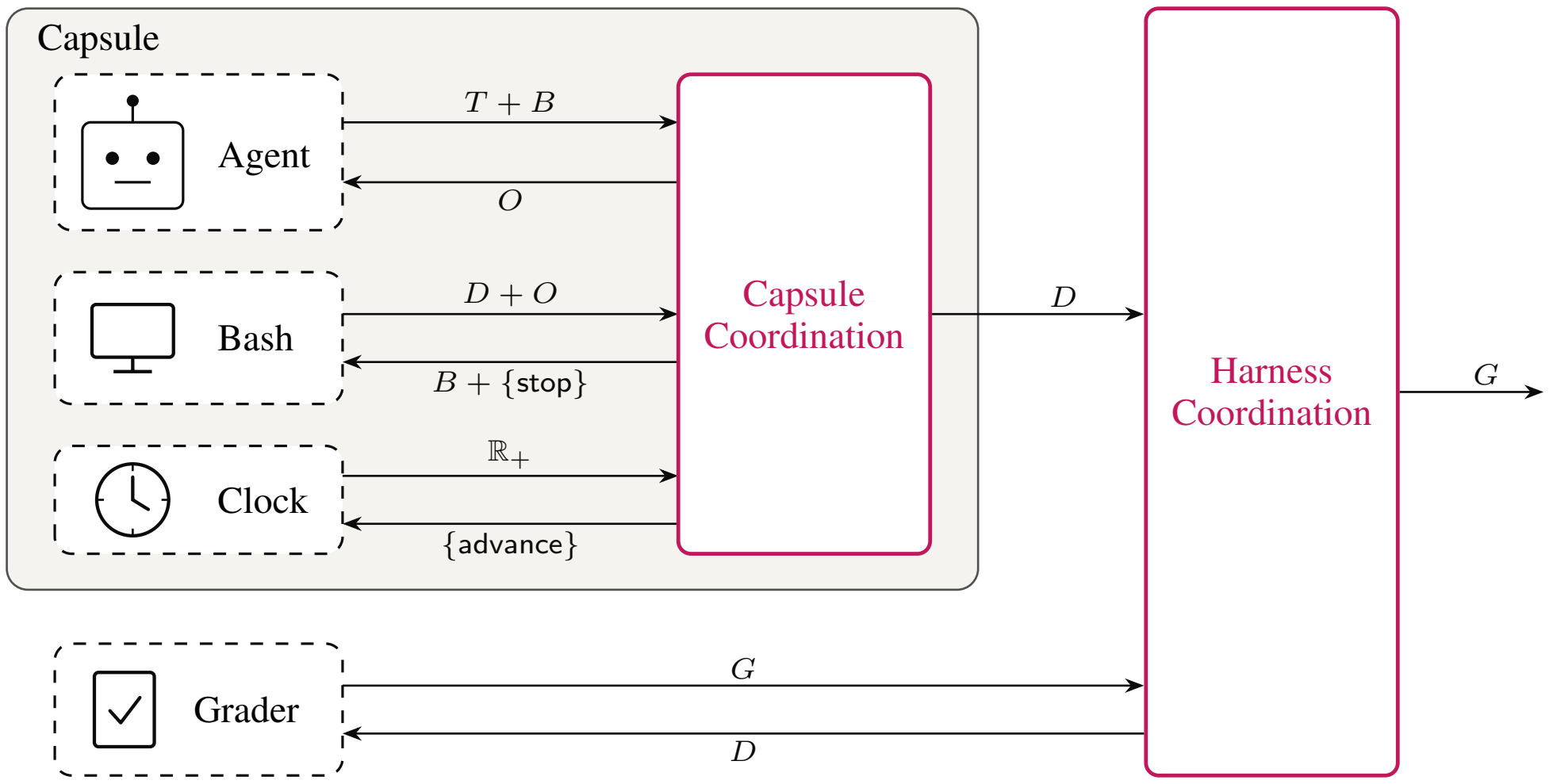

  \centering
  \InputIfFileExists{figures/harness_combined_stacked}{}{\errmessage{figures/harness_combined_stacked.tex is missing}}
  \caption{Our harness connects the capsule of Fig.~\ref{fig:capsule} to the grader of Fig.~\ref{fig:grader} through the harness coordination layer, the box on the far right, which gives the grade as the output of the harness. As in the other figures, the $\mathsf{hold}$ inputs described in the text are not drawn.}
  \label{fig:harness}
\end{figure}

Our harness combines the two pieces we described, the capsule and the grader, by connecting them with a harness coordination layer (Fig.~\ref{fig:harness}) that sends the surrogate model from the capsule to the grader.
The coordination layer then yields the grade as the ultimate output of the harness.

Before capturing the harness in $\Harn$, we address a bookkeeping issue regarding the aforementioned component sockets.
Because $\Harn$ is synchronous, meaning that every component receives an input at every step, we allow components to communicate asynchronously by adding a dummy input, which we call $\mathsf{hold}$, to each of their sockets.
We write $\bar p$ for a socket $p$ with $\mathsf{hold}$ added, so that $\bar p_{\mathrm{agent}} = T\yon^{\{\mathsf{hold}\}} + B\yon^{O+\{\mathsf{hold}\}}$, and likewise for $\bar p_{\mathrm{bash}}$ and $\bar p_{\mathrm{grader}}$.

Finally, we denote our harness in $\Harn$ by
\[
  \chi : \bar p_{\mathrm{agent}}\otimes\bar p_{\mathrm{bash}}\otimes p_{\mathrm{clock}}\otimes\bar p_{\mathrm{grader}}\rightsquigarrow \{\mathsf{running}\}\yon + G.
\]
Here $\chi$ combines the two coordination layers by hierarchical insertion, a construction of $\Harn$ (Appendix~\ref{app:harness}).
The left side lists all of the sockets, while the right side is the interface of the harness as a whole.
During a run, the harness gives a single output that carries no information, which we call $\mathsf{running}$, and accepts a single input that only moves the run on to the next step, which is the term $\{\mathsf{running}\}\yon$.
At the end it gives a grade in $G$ and accepts no further input.
Appendix~\ref{app:harness} gives $\chi$ in full, together with the outputs and inputs that represent waiting, which we have left out here.
This $\chi$ is the only harness used in our study. That is, it is the same for every agent that we test and every case up to the wall-clock cap, which is case dependent.

\subsection{Filling the agent's socket with skills and orchestrators}
\label{sec:filling}

The capsule and the grader described above are the same in every session of the study.
We now shift our focus to what we change across the agents that we test.
Namely, we give some agents skills that encode domain knowledge and guide orchestration, which in $\Harn$ corresponds to filling the agent component socket with different agents.

\subsubsection{Skills}
\label{sec:skills}

We start by describing what a skill is made up of and what it offers the agent.
The instructions and scripts of a skill give the agent domain knowledge for a task it may have to repeat.
The simplest skill consists of instructions alone, prose that the agent reads when the skill is triggered and that gives it more context for the task.
However, everything encoded in a skill is optional for the agent, which may follow the skill's recommendations or leave the skill unused~\cite{li2026skillsbench,jiang2026demystifying}.
We therefore cannot rely on skills to evaluate a run, and the measure of a run is its grade (Section~\ref{sec:grading}).

The instructions and scripts of a skill are files in the filesystem that the Bash executor starts with.
In addition to changing this filesystem, skills give the agent an internal interface, which dictates how the agent interacts with its environment from its own perspective.
Each script gives the agent a new kind of output, a call to the script with values for its arguments, which we call a typed skill call.
As an illustration, we take a hypothetical skill with two scripts, where \texttt{submit\_job} submits a training script to a cluster with a given number of GPUs and \texttt{job\_status} reports on a submitted job.
With this skill, the agent's internal interface is
\[
  p_{\mathrm{agent}}^{\mathrm{int}} = T + B\yon^{O} + C_1\yon^{R_1} + C_2\yon^{R_2},
\]
where $C_1$ is the set of typed skill calls to \texttt{submit\_job}, such as \texttt{submit\_job(train.py, gpus=1)}, and $C_2$ the set of those to \texttt{job\_status}.
The exponent $R_1$ is the set of results that a call to \texttt{submit\_job} can return, and $R_2$ is that set for \texttt{job\_status}.

An agent can have several skills, so we give each of these sets two subscripts, the first for the skill and the second for the script within that skill.
\clustrialblack{Every agent in our study has one skill in common, namely the skill that gives it access to the computing cluster (Section~\ref{sec:arms}), which we call the cluster skill.
We set this skill apart by giving its sets the subscript $\mathrm{clus}$ in place of a skill number, writing $C_{\mathrm{clus},j}$ for the set of typed skill calls to script $j$ of the cluster skill and $R_{\mathrm{clus},j}$ for the set of results that such a call can return.
An agent whose only skill is the cluster skill, with its $m_{\mathrm{clus}}$ scripts, then has the internal interface
\[
  p_{\mathrm{agent}}^{\mathrm{int}} = T + B\yon^{O} + \sum_{j=1}^{m_{\mathrm{clus}}} C_{\mathrm{clus},j}\yon^{R_{\mathrm{clus},j}}.
\]
For the remaining skills, which are given only to some agents, we write $C_{i,j}$ and $R_{i,j}$ in the same way for script $j$ of skill $i$.
An agent with $n$ of these skills, of which skill $i$ has $m_i$ scripts, has the internal interface}{We write $C_{i,j}$ for the set of typed skill calls to script $j$ of skill $i$, and $R_{i,j}$ for the set of results that such a call can return.
For an agent with $n$ skills, of which skill $i$ has $m_i$ scripts, the internal interface that combines all of the skills is}
\[
  p_{\mathrm{agent}}^{\mathrm{int}} = T + B\yon^{O} \clustrialblack{{}+ \sum_{j=1}^{m_{\mathrm{clus}}} C_{\mathrm{clus},j}\yon^{R_{\mathrm{clus},j}}}{} + \sum_{i=1}^{n}\sum_{j=1}^{m_i} C_{i,j}\yon^{R_{i,j}},
\]
which has one term per script.
A skill that consists of instructions alone has no scripts and adds no term.

\begin{figure}[!htbp]
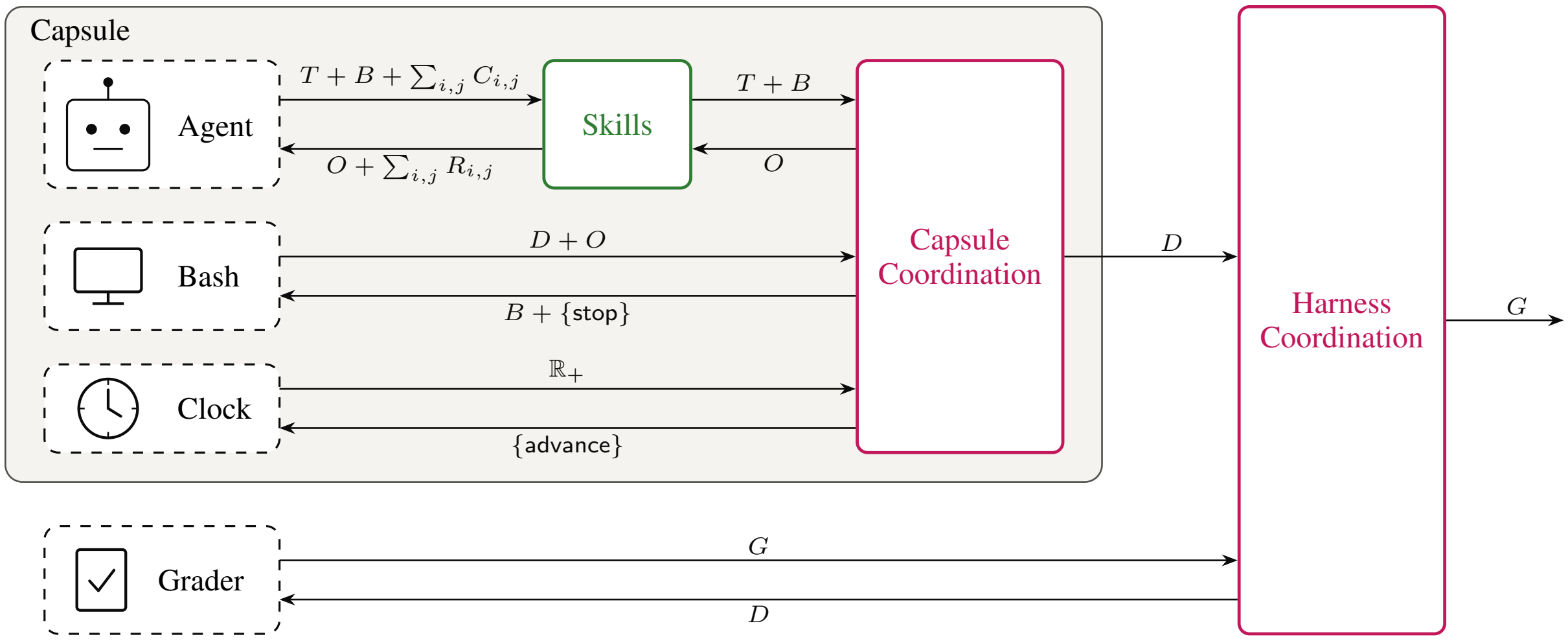

  \centering
  \InputIfFileExists{figures/harness_skills_stacked}{}{\errmessage{figures/harness_skills_stacked.tex is missing}}
  \caption{The harness of Fig.~\ref{fig:harness} with an agent that has skills. The box labeled Skills represents the mapping from the agent's internal interface to the agent's socket, which delivers each typed skill call as a Bash command. The arrows on its left are labeled with the outputs and inputs of the internal interface, each sum taken over the scripts $j$ of the skills $i$, and the arrows on its right with those of the agent's socket, as in Fig.~\ref{fig:harness}. The agent and the mapping together fill the agent's socket, which is its external interface.}
  \label{fig:harness-skills}
\end{figure}

Each typed skill call is delivered as one Bash command, the command that runs the script with the arguments of the call.
The Bash result of that command is passed back to the agent as the result of the call.
We model this delivery (Fig.~\ref{fig:harness-skills}) as a fixed mapping from the agent's internal interface to the agent's socket~\citeharn{Secs.~5.7 and~6.2}.
The capsule thus sees a typed skill call such as \texttt{submit\_job(train.py, gpus=1)} as an ordinary Bash command, which is why the agent's socket is the same with or without skills.
An agent with skills, taken together with this mapping, fills the agent's socket of the harness $\chi$ (Section~\ref{sec:grading}) like any other agent.
The harness is therefore the same irrespective of the skills the agent has.

Beyond the cluster skill, some agents are also given what we call method skills.
Our method skills include one for each of four methods of surrogate modeling: regression, dimensionality reduction, neural operators, and multi-fidelity modeling.
Some of these skills give the agent a starting point for the task~\cite{jiang2026demystifying}.
Because that starting point is an executable default method, the skill provides a working template and not just additional information.
The inputs and outputs of the default roughly match those of the final method.
The agent may adjust the default or replace it with another approach, but because the input and output spaces are fixed, it does not have to guess at the deliverable.
A default is also meant to encourage the agent to checkpoint early, delivering a working model and then improving it instead of assembling the pipeline piece by piece.

Each of these four method skills also ships with a doctor, a script that examines a fitted model and reports what is wrong with it.
The doctor is inspired by the residual checks for emulators~\cite{bastos2009} and by the process that a machine learning practitioner follows when making a surrogate model.
Its findings give the agent cheap quantitative feedback, so that the agent can iterate and apply the fixes the doctor suggests.
Each metric the doctor reports is tied to a failure mode of the model, such as overfitting or a reconstruction floor, and each failure mode comes with a suggested fix.
The skills call the shared core of their doctors from a separate library, which also holds the failure-mode table.
We are not aware of other agent skills that include a doctor of this kind.

\subsubsection{Orchestrators as skills}
\label{sec:orchestrators}

When several method skills such as those of \mbox{Section~\ref{sec:skills}} are available, the agent has to choose among them and order them.
We add an orchestrator for this, in the manner of the hierarchies used to organize large sets of tools~\cite{du2024anytool}.
An orchestrator is a skill that covers all of the method skills and describes how they divide the work and chain together into a workflow.
The orchestrator also lets the agent see which stage is causing a bottleneck, something no single method skill can tell it.
We built two orchestrators, a prose orchestrator and a structured orchestrator, to learn how much tooling reliable surrogate modeling requires.

Both orchestrators recommend a checkpoint-first approach, in which the agent writes a gradable deliverable early and then improves it (Section~\ref{sec:skills}).
A session that waits for one long training run risks having no usable surrogate model when its time limit is reached~\cite{li2026lhtb}.

In the prose orchestrator, written instructions sequence the steps of the work, such as collecting data, fitting the model, and refitting poor models.
The agent holds its own plan and its own retry loop.
The prose orchestrator has no planning tool, but it tells the agent to use the cost of the simulator and the doctors' findings to judge what is feasible and when to stop.

The structured orchestrator also sequences the steps in writing, and it adds planning tools: a plan graph, a preflight check, and a spend ledger.
With them, the agent can make a plan for passing the gate of the case within its wall-clock cap.
We represent each plan as a typed graph in which every node is a skill step, and we call it the plan graph.
A command lays out the steps of the chosen method as a plan graph.
Each edge carries an artifact that one step hands to the next, and the agent can run a check that tests the artifact against the type of its edge.
This type check can catch an error early, before it propagates through the rest of the workflow.
Evaluating an artifact at its edge also lets the agent abort a build that has no chance of passing the gate, which saves time and computational resources.
For example, an agent may decide to use dimensionality reduction.
If the reconstruction error of the reduction exceeds the gate, no surrogate model built on that reduction can pass the gate.
The agent can check the reconstruction error at the edge that carries the reduction, and so learn whether the rest of the graph may still produce a surrogate model that passes the gate.

None of the planning tools are enforced, and nothing executes a graph once it is built.
We audited how often the agents used them and report the result in Appendix~\ref{app:results-usage}.
The plan graph and the spend ledger are files that the agent keeps, and neither the capsule nor the grader reads them (Appendix~\ref{app:arms}).
We left the tools advisory so that the study varies the tooling that an agent is given and not a structure that it is made to follow.

The preflight check is meant to run before the agent collects any data.
It reads the session's deadline from a file in the workspace, and the time until that deadline is the agent's budget.
Where the case has a simulator, the preflight then times a few simulator calls.
With these timings, the agent can calibrate its plan to what is feasible within its budget.
If the agent runs the command that lays out the graph, the command refuses a plan that the preflight found infeasible.
The agent can still decline the planning tools altogether, so this refusal binds only an agent that has chosen to plan.
Without the preflight, an agent might start to sample a small part of the input space densely and not realize that it cannot simulate every point before the wall-clock cap.

The agent replans when it uses the structured orchestrator to build a new plan graph.
Its decisions in a replan follow from the doctors' findings and from the spend ledger.
The preflight judges the first plan against the full budget, so a replan built from the same information may run past the wall-clock cap.
The ledger records the earlier attempts and what they spent, so that a replan can be judged against what remains.
The ledger tracks simulator calls and compute separately, because the two are spent differently.
Data from simulator calls can be reused, so a replan can keep the existing data even when it changes the model architecture.
Compute is spent again for every fit, so it is strictly cumulative.
The ledger also keeps the whole history, with the status of each plan, and each replan names its parent plan and the reason for the change.

We expose each orchestrator to the agent as a skill, so it leaves the harness as it is and changes the same two things as the skills of Section~\ref{sec:skills}.
To set the prose orchestrator apart, we give its sets the subscript $\mathrm{orch}$ in place of a skill number, writing $C_{\mathrm{orch},j}$ for the set of typed skill calls to script $j$ of the prose orchestrator and $R_{\mathrm{orch},j}$ for the set of results that such a call can return.
With the prose orchestrator, which has $m_{\mathrm{orch}}$ scripts, the agent's internal interface is
\[
  p_{\mathrm{agent}}^{\mathrm{int},\mathrm{orch}} = T + B\yon^{O} + \sum_{j=1}^{m_{\mathrm{clus}}} C_{\mathrm{clus},j}\yon^{R_{\mathrm{clus},j}} + \sum_{i=1}^{n}\sum_{j=1}^{m_i} C_{i,j}\yon^{R_{i,j}} + \sum_{j=1}^{m_{\mathrm{orch}}} C_{\mathrm{orch},j}\yon^{R_{\mathrm{orch},j}},
\]
which is the internal interface of Section~\ref{sec:skills} with one more term for each script of the prose orchestrator.
An agent has at most one orchestrator, so the structured orchestrator is given in place of the prose orchestrator and not in addition to it.
It is a skill of its own, whose scripts include those of its planning tools.
We give its sets the subscript $\mathrm{plan}$, writing $C_{\mathrm{plan},j}$ for the set of typed skill calls to script $j$ of the structured orchestrator and $R_{\mathrm{plan},j}$ for the set of results that such a call can return.
With the structured orchestrator, which has $m_{\mathrm{plan}}$ scripts, the agent's internal interface is
\[
  p_{\mathrm{agent}}^{\mathrm{int},\mathrm{plan}} = T + B\yon^{O} + \sum_{j=1}^{m_{\mathrm{clus}}} C_{\mathrm{clus},j}\yon^{R_{\mathrm{clus},j}} + \sum_{i=1}^{n}\sum_{j=1}^{m_i} C_{i,j}\yon^{R_{i,j}} + \sum_{j=1}^{m_{\mathrm{plan}}} C_{\mathrm{plan},j}\yon^{R_{\mathrm{plan},j}},
\]
where the sum over the scripts of the structured orchestrator stands in place of the sum over those of the prose orchestrator.
The mapping to the agent's socket delivers a call to a script of the orchestrator as one Bash command, like every other typed skill call, so the harness $\chi$ is the same with either orchestrator, or with none.

%% file: figures/harness_capsule_stacked_closed.tex
\begin{tikzpicture}[
    >={Stealth[length=1.6mm]},
    font=\footnotesize,
    slot/.style={draw=harnink,dashed,rounded corners=4pt,fill=white,line width=0.6pt},
    pinkbox/.style={draw=harnpink,rounded corners=3pt,fill=white,align=center,inner sep=3pt,line width=0.9pt,text=harnpink},
    panel/.style={draw=harnink2,rounded corners=5pt,fill=harnpanel,line width=0.5pt},
    lab/.style={font=\scriptsize,inner sep=1.5pt},
    arr/.style={->,harnink,line width=0.5pt},
    route/.style={harnpink,line width=0.7pt,rounded corners=3pt},
  ]
  \draw[panel] (0,0) rectangle (8.1,4.85);
  \node[anchor=west,inner sep=0pt] at (0.25,4.58) {Capsule};

  \draw[slot] (0.4,3.0) rectangle (2.8,4.3);
  \begin{scope}[shift={(1.05,3.6)}]
    \draw[harnink,line width=0.6pt,fill=white,rounded corners=2pt] (-0.42,-0.42) rectangle (0.42,0.3);
    \fill[harnink] (-0.17,0.0) circle (0.055) (0.17,0.0) circle (0.055);
    \draw[harnink,line width=0.6pt] (-0.15,-0.2) -- (0.15,-0.2);
    \draw[harnink,line width=0.6pt] (0,0.3) -- (0,0.44);
    \fill[harnink] (0,0.48) circle (0.05);
  \end{scope}
  \node[anchor=west,inner sep=1.5pt] at (1.7,3.6) {Agent};

  \draw[slot] (0.4,1.55) rectangle (2.8,2.65);
  \begin{scope}[shift={(1.05,2.12)}]
    \draw[harnink,line width=0.8pt,rounded corners=1pt] (-0.34,-0.18) rectangle (0.34,0.26);
    \draw[harnink,line width=0.8pt] (0,-0.18) -- (0,-0.3) (-0.16,-0.3) -- (0.16,-0.3);
  \end{scope}
  \node[anchor=west,inner sep=1.5pt] at (1.7,2.1) {Bash};

  \draw[slot] (0.4,0.3) rectangle (2.8,1.2);
  \begin{scope}[shift={(1.05,0.75)}]
    \draw[harnink,line width=0.8pt,fill=white] (0,0) circle (0.3);
    \draw[harnink,line width=0.8pt,line cap=round] (0,0.19) -- (0,0) -- (0.13,-0.08);
    \foreach \a in {0,90,180,270} \draw[harnink,line width=0.5pt] (\a:0.24) -- (\a:0.3);
  \end{scope}
  \node[anchor=west,inner sep=1.5pt] at (1.7,0.75) {Clock};

  \draw[arr] (2.8,3.9) -- node[lab,above] {$T+B$} (5.6,3.9);
  \draw[arr] (5.6,3.4) -- node[lab,below] {$O$} (2.8,3.4);
  \draw[arr] (2.8,2.3) -- node[lab,above] {$D+O$} (5.6,2.3);
  \draw[arr] (5.6,1.9) -- node[lab,below] {$B+\{\mathsf{stop}\}$} (2.8,1.9);
  \draw[arr] (2.8,0.95) -- node[lab,above] {$\mathbb{R}_{+}$} (5.6,0.95);
  \draw[arr] (5.6,0.55) -- node[lab,below] {$\{\mathsf{advance}\}$} (2.8,0.55);

  \node[pinkbox,minimum width=21mm,minimum height=40mm] (co) at (6.65,2.3) {Capsule\\Coordination};
  \draw[arr] (co.east) -- node[lab,above,pos=0.68] {$D$} (9.0,2.3);
\end{tikzpicture}

%% file: figures/harness_grader_stacked.tex
\begin{tikzpicture}[
    >={Stealth[length=1.6mm]},
    font=\footnotesize,
    slot/.style={draw=harnink,dashed,rounded corners=4pt,fill=white,line width=0.6pt},
    lab/.style={font=\scriptsize,inner sep=1.5pt},
    arr/.style={->,harnink,line width=0.5pt},
  ]
  \draw[slot] (0.4,0) rectangle (2.8,1.1);
  \begin{scope}[shift={(0.98,0.55)}]
    \draw[harnink,line width=0.8pt,rounded corners=1pt,fill=white] (-0.25,-0.31) rectangle (0.25,0.31);
    \draw[harnink,line width=0.8pt,line cap=round,line join=round] (-0.12,-0.01) -- (-0.03,-0.11) -- (0.13,0.1);
  \end{scope}
  \node[anchor=west,inner sep=1.5pt] at (1.5,0.55) {Grader};
  \draw[arr] (2.8,0.75) -- node[lab,above] {$G$} (5.6,0.75);
  \draw[arr] (5.6,0.35) -- node[lab,below] {$D$} (2.8,0.35);
\end{tikzpicture}

%% file: figures/harness_combined_stacked.tex
\begin{tikzpicture}[
    >={Stealth[length=1.6mm]},
    font=\footnotesize,
    slot/.style={draw=harnink,dashed,rounded corners=4pt,fill=white,line width=0.6pt},
    pinkbox/.style={draw=harnpink,rounded corners=3pt,fill=white,align=center,inner sep=3pt,line width=0.9pt,text=harnpink},
    panel/.style={draw=harnink2,rounded corners=5pt,fill=harnpanel,line width=0.5pt},
    lab/.style={font=\scriptsize,inner sep=1.5pt},
    arr/.style={->,harnink,line width=0.5pt},
    route/.style={harnpink,line width=0.7pt,rounded corners=3pt},
  ]
  \begin{scope}[shift={(0,1.55)}]
    \draw[panel] (0,0) rectangle (8.1,4.85);
    \node[anchor=west,inner sep=0pt] at (0.25,4.58) {Capsule};

    \draw[slot] (0.4,3.0) rectangle (2.8,4.3);
    \begin{scope}[shift={(1.05,3.6)}]
      \draw[harnink,line width=0.6pt,fill=white,rounded corners=2pt] (-0.42,-0.42) rectangle (0.42,0.3);
      \fill[harnink] (-0.17,0.0) circle (0.055) (0.17,0.0) circle (0.055);
      \draw[harnink,line width=0.6pt] (-0.15,-0.2) -- (0.15,-0.2);
      \draw[harnink,line width=0.6pt] (0,0.3) -- (0,0.44);
      \fill[harnink] (0,0.48) circle (0.05);
    \end{scope}
    \node[anchor=west,inner sep=1.5pt] at (1.7,3.6) {Agent};

    \draw[slot] (0.4,1.55) rectangle (2.8,2.65);
    \begin{scope}[shift={(1.05,2.12)}]
      \draw[harnink,line width=0.8pt,rounded corners=1pt] (-0.34,-0.18) rectangle (0.34,0.26);
      \draw[harnink,line width=0.8pt] (0,-0.18) -- (0,-0.3) (-0.16,-0.3) -- (0.16,-0.3);
    \end{scope}
    \node[anchor=west,inner sep=1.5pt] at (1.7,2.1) {Bash};

    \draw[slot] (0.4,0.3) rectangle (2.8,1.2);
    \begin{scope}[shift={(1.05,0.75)}]
      \draw[harnink,line width=0.8pt,fill=white] (0,0) circle (0.3);
      \draw[harnink,line width=0.8pt,line cap=round] (0,0.19) -- (0,0) -- (0.13,-0.08);
      \foreach \a in {0,90,180,270} \draw[harnink,line width=0.5pt] (\a:0.24) -- (\a:0.3);
    \end{scope}
    \node[anchor=west,inner sep=1.5pt] at (1.7,0.75) {Clock};

    \draw[arr] (2.8,3.9) -- node[lab,above] {$T+B$} (5.6,3.9);
    \draw[arr] (5.6,3.4) -- node[lab,below] {$O$} (2.8,3.4);
    \draw[arr] (2.8,2.3) -- node[lab,above] {$D+O$} (5.6,2.3);
    \draw[arr] (5.6,1.9) -- node[lab,below] {$B+\{\mathsf{stop}\}$} (2.8,1.9);
    \draw[arr] (2.8,0.95) -- node[lab,above] {$\mathbb{R}_{+}$} (5.6,0.95);
    \draw[arr] (5.6,0.55) -- node[lab,below] {$\{\mathsf{advance}\}$} (2.8,0.55);

    \node[pinkbox,minimum width=21mm,minimum height=40mm] (co) at (6.65,2.3) {Capsule\\Coordination};
  \end{scope}

  \draw[slot] (0.4,0) rectangle (2.8,1.1);
  \begin{scope}[shift={(0.98,0.55)}]
    \draw[harnink,line width=0.8pt,rounded corners=1pt,fill=white] (-0.25,-0.31) rectangle (0.25,0.31);
    \draw[harnink,line width=0.8pt,line cap=round,line join=round] (-0.12,-0.01) -- (-0.03,-0.11) -- (0.13,0.1);
  \end{scope}
  \node[anchor=west,inner sep=1.5pt] at (1.5,0.55) {Grader};

  \node[pinkbox,minimum width=21mm,minimum height=64mm] (outer) at (10.55,3.2) {Harness\\Coordination};
  \draw[arr] (co.east) -- node[lab,above,pos=0.62] {$D$} (outer.west |- co.east);
  \draw[arr] (2.8,0.75) -- node[lab,above] {$G$} (outer.west |- 0,0.75);
  \draw[arr] (outer.west |- 0,0.35) -- node[lab,below] {$D$} (2.8,0.35);
  \draw[arr] (outer.east) -- node[lab,above,pos=0.6] {$G$} ++(1.2,0);
\end{tikzpicture}

%% file: figures/harness_skills_stacked.tex
\begin{tikzpicture}[
    >={Stealth[length=1.6mm]},
    font=\footnotesize,
    slot/.style={draw=harnink,dashed,rounded corners=4pt,fill=white,line width=0.6pt},
    pinkbox/.style={draw=harnpink,rounded corners=3pt,fill=white,align=center,inner sep=3pt,line width=0.9pt,text=harnpink},
    greenbox/.style={draw=harngreen,rounded corners=3pt,fill=white,align=center,inner sep=3pt,line width=0.9pt,text=harngreen},
    panel/.style={draw=harnink2,rounded corners=5pt,fill=harnpanel,line width=0.5pt},
    lab/.style={font=\scriptsize,inner sep=1.5pt},
    arr/.style={->,harnink,line width=0.5pt},
  ]
  \def\dx{3.1}
  \begin{scope}[shift={(0,1.55)}]
    \draw[panel] (0,0) rectangle ({8.1+\dx},4.85);
    \node[anchor=west,inner sep=0pt] at (0.25,4.58) {Capsule};

    \draw[slot] (0.4,3.0) rectangle (2.8,4.3);
    \begin{scope}[shift={(1.05,3.6)}]
      \draw[harnink,line width=0.6pt,fill=white,rounded corners=2pt] (-0.42,-0.42) rectangle (0.42,0.3);
      \fill[harnink] (-0.17,0.0) circle (0.055) (0.17,0.0) circle (0.055);
      \draw[harnink,line width=0.6pt] (-0.15,-0.2) -- (0.15,-0.2);
      \draw[harnink,line width=0.6pt] (0,0.3) -- (0,0.44);
      \fill[harnink] (0,0.48) circle (0.05);
    \end{scope}
    \node[anchor=west,inner sep=1.5pt] at (1.7,3.6) {Agent};

    \draw[slot] (0.4,1.55) rectangle (2.8,2.65);
    \begin{scope}[shift={(1.05,2.12)}]
      \draw[harnink,line width=0.8pt,rounded corners=1pt] (-0.34,-0.18) rectangle (0.34,0.26);
      \draw[harnink,line width=0.8pt] (0,-0.18) -- (0,-0.3) (-0.16,-0.3) -- (0.16,-0.3);
    \end{scope}
    \node[anchor=west,inner sep=1.5pt] at (1.7,2.1) {Bash};

    \draw[slot] (0.4,0.3) rectangle (2.8,1.2);
    \begin{scope}[shift={(1.05,0.75)}]
      \draw[harnink,line width=0.8pt,fill=white] (0,0) circle (0.3);
      \draw[harnink,line width=0.8pt,line cap=round] (0,0.19) -- (0,0) -- (0.13,-0.08);
      \foreach \a in {0,90,180,270} \draw[harnink,line width=0.5pt] (\a:0.24) -- (\a:0.3);
    \end{scope}
    \node[anchor=west,inner sep=1.5pt] at (1.7,0.75) {Clock};

    \node[pinkbox,minimum width=21mm,minimum height=40mm] (co) at ({6.65+\dx},2.3) {Capsule\\Coordination};

    \node[greenbox,minimum width=15mm,minimum height=13mm] (sk) at (6.25,3.65) {Skills};
    \draw[arr] (2.8,3.9) -- node[lab,above] {$T+B+\sum_{i,j}C_{i,j}$} (sk.west |- 0,3.9);
    \draw[arr] (sk.west |- 0,3.4) -- node[lab,below] {$O+\sum_{i,j}R_{i,j}$} (2.8,3.4);
    \draw[arr] (sk.east |- 0,3.9) -- node[lab,above] {$T+B$} (co.west |- 0,3.9);
    \draw[arr] (co.west |- 0,3.4) -- node[lab,below] {$O$} (sk.east |- 0,3.4);

    \draw[arr] (2.8,2.3) -- node[lab,above] {$D+O$} (co.west |- 0,2.3);
    \draw[arr] (co.west |- 0,1.9) -- node[lab,below] {$B+\{\mathsf{stop}\}$} (2.8,1.9);
    \draw[arr] (2.8,0.95) -- node[lab,above] {$\mathbb{R}_{+}$} (co.west |- 0,0.95);
    \draw[arr] (co.west |- 0,0.55) -- node[lab,below] {$\{\mathsf{advance}\}$} (2.8,0.55);
  \end{scope}

  \draw[slot] (0.4,0) rectangle (2.8,1.1);
  \begin{scope}[shift={(0.98,0.55)}]
    \draw[harnink,line width=0.8pt,rounded corners=1pt,fill=white] (-0.25,-0.31) rectangle (0.25,0.31);
    \draw[harnink,line width=0.8pt,line cap=round,line join=round] (-0.12,-0.01) -- (-0.03,-0.11) -- (0.13,0.1);
  \end{scope}
  \node[anchor=west,inner sep=1.5pt] at (1.5,0.55) {Grader};

  \node[pinkbox,minimum width=21mm,minimum height=64mm] (outer) at ({10.55+\dx},3.2) {Harness\\Coordination};
  \draw[arr] (co.east) -- node[lab,above,pos=0.62] {$D$} (outer.west |- co.east);
  \draw[arr] (2.8,0.75) -- node[lab,above] {$G$} (outer.west |- 0,0.75);
  \draw[arr] (outer.west |- 0,0.35) -- node[lab,below] {$D$} (2.8,0.35);
  \draw[arr] (outer.east) -- node[lab,above,pos=0.6] {$G$} ++(1.2,0);
\end{tikzpicture}

%% file: sections/study_design.tex
\section{Study design}
\label{sec:study-design}

\subsection{Arms}
\label{sec:arms}

\begin{figure}[t]
  \centering
  \includegraphics[width=\textwidth]{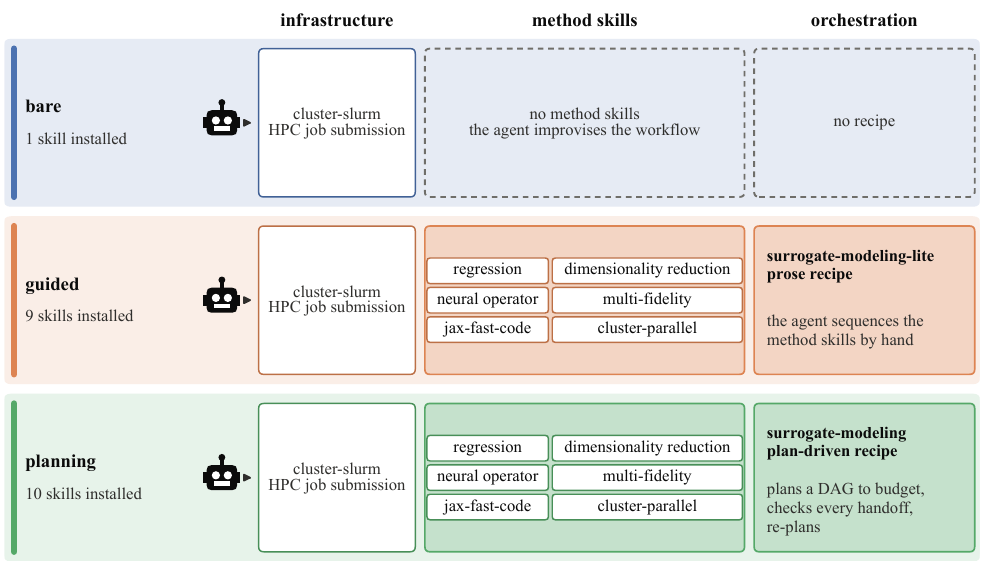}
  \caption{The three arms as a skill stack. The \bare agent has only the cluster-submission skill, the \guided arm adds method skills and a prose sequencing recipe, and the \planning arm replaces that recipe with a structured orchestrator that plans the workflow as a graph and checks each step. The count in each row also includes a shared diagnostics library, and in the \planning row a plan-graph library, which are not drawn.}
  \label{fig:overview-arms}
\end{figure}

To characterize the effects of adding tooling to the agent, we perform a multi-arm study.
The baseline, which we call the \emph{\bare} arm, is simply an agent with no skills except a skill that provides access to a computing cluster.
We do this because we want to explore how adding additional tooling changes surrogate generation, not how access to different resources changes the outcome.
The second arm, the \emph{\guided} arm, introduces method skills and a prose orchestrator that describes how to use them. 
The third arm, the \emph{\planning} arm, replaces the prose orchestrator with a structured orchestrator that has a preflight check, a plan graph, and a spend ledger. 
Fig.~\ref{fig:overview-arms} shows exactly what each configuration contains.
Everything else in our experiments is held constant to isolate the effect of the level of tooling.
This includes CPU/GPU cluster access, the isolation capsule, deliverable contract, and grader.
The brief for each case is also identical text across all three arms, and every session of a case starts from the same Python environment with pinned package versions.
One thing not held perfectly constant was the cluster queue. 
Because the cluster is shared with other users, each replication and each arm experiences a slightly different queue time.
The agent submits its jobs to the cluster through the scheduler.
Each GPU job receives one H100, 14 CPU cores and about 129\,GB of memory, while CPU jobs are not limited.
In all ten cases a session is started only when a GPU is free for it, and its time limit begins at admission.
The wait before a session starts is therefore not charged.
Once the session has started, however, the clock never pauses, so any time its jobs spend in the queue counts against the wall-clock cap and nothing is added back.
Each session may run one GPU job at a time in every arm.
Session admission thus makes the start of every session equal but not the rest of it, since a later job can still wait in the queue and that wait differs from session to session.
Because the rule is the same in every arm, the loss is not tied to an arm by design.
We logged the queue wait of every job.
The median wait of a GPU job was 61, 75 and 87 seconds in the \bare, \guided and \planning arms, and the largest was 95, 71 and 58 minutes.
Counting only the scheduler's queue, the largest wait was 20, 21 and 51 minutes, and no failed session spent more than about 10\% of its time waiting with none of its jobs running.
The longest waits are jobs held behind an earlier GPU job of the same session.

The model is deployed through an Azure AI Foundry endpoint and pinned as Opus 5.5 at effort level high and Claude Code 2.1.312.
The 300 sessions started between November 23 and December 3, 2026.
The different arms of the study only change what tooling the agent session has access to.
The \bare arm has only the cluster skill, and the \guided arm adds the method skills and a prose orchestrator for using them.
The \planning arm replaces the prose orchestrator with the structured orchestrator.
Because the model, the compute, the time limit, the brief and the grader are the same in all three, a difference between arms reflects the agent's tooling rather than its resources.

For each case, the capsule, the grader, the two coordinations $\chi$, and the agent's socket $p_{\mathrm{agent}}=T+B\yon^{O}$ of Sections~\ref{sec:run-isolation} and~\ref{sec:grading} are the same in every arm.
An arm changes only the skill files in the starting filesystem of the Bash executor and, with the scripts among them, the agent's internal interface with its mapping to the socket.
The three arms, shown as the rows of Fig.~\ref{fig:overview-arms}, have the internal interfaces given in Sections~\ref{sec:skills} and~\ref{sec:orchestrators}.
The \bare arm has only the cluster skill, whose scripts submit and monitor jobs, so its internal interface is
\[
  T + B\yon^{O} + \sum_{j=1}^{m_{\mathrm{clus}}} C_{\mathrm{clus},j}\yon^{R_{\mathrm{clus},j}}.
\]
The \guided arm adds the scripts of the method skills, their doctors among them, and those of the prose orchestrator, which extends the interface to
\[
  T + B\yon^{O} + \sum_{j=1}^{m_{\mathrm{clus}}} C_{\mathrm{clus},j}\yon^{R_{\mathrm{clus},j}} + \sum_{i=1}^{n}\sum_{j=1}^{m_i} C_{i,j}\yon^{R_{i,j}} + \sum_{j=1}^{m_{\mathrm{orch}}} C_{\mathrm{orch},j}\yon^{R_{\mathrm{orch},j}}.
\]
The \planning arm has the same cluster skill and method skills as the \guided arm, and it has the structured orchestrator in place of the prose orchestrator, so its internal interface is
\[
  T + B\yon^{O} + \sum_{j=1}^{m_{\mathrm{clus}}} C_{\mathrm{clus},j}\yon^{R_{\mathrm{clus},j}} + \sum_{i=1}^{n}\sum_{j=1}^{m_i} C_{i,j}\yon^{R_{i,j}} + \sum_{j=1}^{m_{\mathrm{plan}}} C_{\mathrm{plan},j}\yon^{R_{\mathrm{plan},j}},
\]
where the last sum runs over the scripts of the structured orchestrator, which include those of the preflight check, plan graph, and spend ledger.

\subsection{Statistical method}
\label{sec:statistics}

Every session is accounted for, either a pass or a fail, given by the grader.
By repeating each case at every arm, we are able to get a more accurate characterization of the agents' capabilities~\cite{miller2024}.
The number of repetitions follows from the claim we want to be able to make.
For a given case and arm, we want to state with 95\% posterior probability that the agent delivers a passing surrogate at least 75\% of the time.
We choose the number of sessions per case and arm, $R$, as the smallest for which this claim is within reach.

Each session of case $c$ in arm $a$ contributes one binary outcome,
\begin{equation*}
  y_{c,a,r} =
  \begin{cases}
    1 & \text{pass,}\\
    0 & \text{fail,}
  \end{cases}
  \qquad r = 1,\dots,R .
\end{equation*}
We model the $R$ sessions as independent given a pass probability $\theta_{c,a}$,
\begin{equation*}
  y_{c,a,r}\mid\theta_{c,a} \sim \mathrm{Bernoulli}(\theta_{c,a}),
  \qquad
  S_{c,a} = \sum_{r=1}^{R} y_{c,a,r} .
\end{equation*}
We drop the subscripts from here on.
A uniform prior on $\theta$ gives the posterior
\begin{equation*}
  \theta\mid S,R \sim \mathrm{Beta}(S+1,\;R-S+1),
\end{equation*}
with distribution function $F_{S,R}$.
The claim is a statement about this posterior distribution of the pass rate.
Writing $\theta_0$ for the target pass rate and $\gamma$ for the credibility, the two quantities of interest are the posterior probability that the pass rate is at least $\theta_0$ and the one-sided lower bound at credibility $\gamma$,
\begin{equation}
  \Pr(\theta\ge\theta_0\mid S,R) = 1 - F_{S,R}(\theta_0),
  \qquad
  L_\gamma = F_{S,R}^{-1}(1-\gamma).
  \label{eq:pass-claim}
\end{equation}
We report both for every case and arm.
The claim holds for a case and arm when the probability is at least $\gamma$, or equivalently when $L_\gamma\ge\theta_0$.
Our target pass rate is $\theta_0 = 0.75$ and the credibility is $\gamma = 0.95$.
No record supports the claim better than one in which every session passes.
In that case $F_{R,R}(x) = x^{R+1}$ and the probability in Eq.~\eqref{eq:pass-claim} is $1-\theta_0^{R+1}$.
The smallest $R$ for which a perfect record reaches $\gamma$ is
\begin{equation*}
  R_{\min} = \max\!\left(1,\left\lceil\frac{\log(1-\gamma)}{\log\theta_0}\right\rceil-1\right),
\end{equation*}
which is 10 for our choices.
We therefore repeat every case ten times per arm, 300 sessions in all.
Ten passes in ten sessions give a probability of 0.958 and a lower bound of 0.762.
A single failure loses the claim, since nine passes in ten give a probability of 0.803, which is below $\gamma$, and a lower bound on the pass rate of 0.636, which is below $\theta_0$.

This is a demanding standard by design.
An agent whose true pass rate is $\theta$ passes all $R$ sessions with probability $\theta^{R}$, which is 0.35 for $\theta = 0.9$ and $R = 10$.
Meeting the claim is therefore strong evidence of reliability, while missing it is not evidence that the pass rate is below $\theta_0$.
For a case and arm that misses the claim, the lower bound $L_\gamma$ states what the sessions do support.
However, ten sessions only coarsely characterize the pass rate.
The posterior standard deviation is at most 0.139 at $R = 10$, so the design separates reliable configurations from unreliable ones and does not resolve small differences between them.
Each case and arm has its own posterior. We do not pool the cases in a hierarchical model, and we make no joint claim that all 30 hold at once.

\subsection{Benchmark Problems}
\label{sec:benchmark-problems}
To evaluate the agents, we benchmark on ten nontrivial surrogate-modeling problems.
Each case is graded as described in \mbox{Section~\ref{sec:grading}}, against a gate set for that case.
There are three broad classes of maps, in order of output size. Two cases map table rows to scalars, two map a field to a single scalar, and six map a field to a field, of which one is a steady-state problem and five are trajectory continuations.
The input size spans from eight mixture variables to ten frames of a \mbox{$1024^2$} grid with four channels.
The simulator cost per call ranges from under \mbox{0.01\,s} on one CPU core to between 15 and 18 minutes on an H100 GPU.
Eight of the cases' data is generated from a simulator and two of the cases come with fixed, tabular data.
For diversity in the corpus, we include one multi-fidelity case and one multi-output case.
The gates and wall-clock caps are adjusted per case based on their difficulty. 

The graded metrics belong to three families.
Three cases use the root mean square error (RMSE) divided by the standard deviation of the test targets, and where a case has several outputs, the metric averages this ratio over them.
The six PDE cases use the normalized RMSE (nRMSE) of PDEBench~\cite{takamoto2022}.
This metric divides the spatial RMSE of each frame by the spatial root mean square of that target frame and averages the ratios.
One case uses the mean absolute percentage error.

Designing a case means choosing its gate and its time limit before any session is run.
The aim for a gate is that it can be met, but not trivially, so that a simple baseline fails it and a competent surrogate model passes it.
Where published scores exist, the gate is set from them.
Otherwise it is set from reference surrogate models that we built by hand and from preliminary runs.
The Autoinjector is a well-studied problem in our lab, and its gate comes from preliminary runs.
Each time limit was chosen from the time that the reference fits and preliminary runs needed.
A brief summary of the case properties can be seen in Table~\ref{tab:cases} and the full details for each problem can be seen in Appendix~\ref{app:cases}.

\begin{table}[t]
  \centering
  \caption{The ten benchmark cases where gate is the nRMSE
    threshold ($^{a}$~per output; $^{b}$~PDEBench per-channel nRMSE; $^{c}$~mean absolute percentage error); golden is the size of the sequestered golden test set; cap is the wall-clock limit per run in minutes.}
  \label{tab:cases}
  \footnotesize
  \tablecases
\end{table}

\subsubsection{Tabular datasets}

Two cases use real data, having no closed form solution.
The test rows are sequestered in both cases. The agent sees only training and validation rows for Concrete and only training runs for Autoinjector, so its own hold-out is its only self-check.
The exact splits can be seen in Appendix~\ref{app:datasets}.
The concrete strength problem is a small and noisy data problem from the UCI concrete compressive strength dataset~\cite{yeh1998}.
The autoinjector data is from a physics-based model of a spring-driven autoinjector~\cite{zhong2022framework}.
The autoinjector data goes from ten inputs to four outputs, forming the corpus's only multi-output case.
By bringing in these fixed dataset cases, the agents demonstrate the ability to make surrogates when they do not have access to a simulator to generate more data.
And by choosing engineering-based examples we evaluate how the agent performs when it cannot exploit a known governing equation.

\par

\subsubsection{Field-to-scalar simulators}

Two cases map a field to a single scalar, and unlike the tabular cases, the agent is given a finite-element simulator in the workspace and generates its own training data.
The Beams2D problem uses the simulator of EngiBench~\cite{felten2025engibench} to map a density field on a $100\times50$ grid and a load position to the logarithm of the compliance.
We pose our own task on random designs rather than using their benchmark split.
The Mechanical MNIST problem~\cite{lejeune2020mechanical} reads a $28\times28$ MNIST bitmap as a stiffness map and predicts the strain energy at full extension.
The two cases differ in the cost of their data, and Beams2D data are cheap because a solve takes about 0.02\,s.
Mechanical MNIST is the corpus's only multi-fidelity case, where a session may run at most 150 fine solves but as many coarse solves as it likes.
With these cases, the agents demonstrate the ability to reduce a high-dimensional input to a single quantity of interest.
Mechanical MNIST also requires them to decide how to spend a few accurate solves alongside an abundant cheap approximation.
The details of both simulators can be seen in Appendix~\ref{app:structural}.

\subsubsection{Field-to-field simulators}

The remaining six cases map a field to a field.
As in the field-to-scalar cases, the agent's workspace provides a simulator that generates samples of the field of interest for training its surrogate model, and the details about the simulators can be seen in Appendix~\ref{app:pde}.
Five of the six cases follow PDEBench~\cite{takamoto2022}, all but Kuramoto--Sivashinsky, and all six are graded on its nRMSE.
PDEBench is a benchmark suite built because scientific machine learning had no ready-to-use benchmark.
Darcy flow 2-D is the one steady-state case, mapping a two-valued permeability field to the pressure field on a $128^2$ grid.
The other five are trajectory continuation problems, in which the surrogate model sees the first time steps and must predict the rest.
Data are cheap in every case but Kelvin--Helmholtz, with a sample costing under a second on one CPU core.
Burgers 1-D is nonlinear, and its advection process forms shocks, so the surrogate model must propagate near-discontinuities.
Kuramoto--Sivashinsky 1-D is chaotic, and the surrogate must predict over a window of 1.8 Lyapunov times.
It is simulated with the solver of APEBench~\cite{koehler2024apebench} in the configuration of PDE-Refiner~\cite{lippe2023pderefiner}.
Diffusion--reaction 2-D is nonlinear, from the cubic reaction term, but it is dissipative so the roll-out is more forgiving.
Shallow water 2-D is a radial dam break.
Unlike PDEBench, which varies the radius only, it varies the radius, inner depth and center, so the surrogate must infer them from the ten frames it sees.
Kelvin--Helmholtz 2-D is an instability where the multi-scale vortices are very sensitive to initial conditions, and long 15-minute per-trajectory simulations mean that the agent has limited access to the data, hence the generous accuracy threshold.
Appendix~B, Figs.~\ref{fig:case-beams} to \ref{fig:case-kh}, shows one sample of each simulator case.

%% file: sections/results.tex
\section{Results}
\label{sec:results}

\subsection{Integrity of the harness}
\label{sec:results-harness}

The results that follow hold only if the harness fairly characterizes every session, so we audited all 300 transcripts after the sessions ended.
The audit reads every tool call, including the agent's commands, the paths of the files it touched and the contents of the files it wrote, and the code of every delivered model.
It found no access to a golden test set, no download of data or of a pretrained model, no read of another session's files and no write to the harness's files.
No delivered model imports or calls the simulator, and the only downloads were installs of software.
The audit matches patterns and each call that it flagged was then read, but it does not cover the output that the tools returned and it is not a line-by-line reading of the transcripts.
The further check on the two cases built on published data is in \mbox{Appendix~\ref{app:results}}, along with the other additional results for this section.

The audit also revealed what the harness permits, since six sessions delivered a model that integrates equations itself.
None of the six calls the simulator or uses its code, and all six pass, with the two lowest errors on Diffusion--reaction and the four lowest on Kelvin--Helmholtz.
We kept them in the corpus because the task did not forbid them.
Every session received a grade from the grader, 283 received a pass and 17 received a fail, and none was excluded.
The grader loaded every gradable model as it was delivered, applied the criteria described in \mbox{Section~\ref{sec:grading}}, and never needed its retry.
We therefore conclude that the harness fairly characterizes all 300 sessions.

\subsection{What the tooling did not change}
\label{sec:results-pass}
\label{sec:results-accuracy}

Outside one case, the added tooling did not change how often the agent passed or how accurate its surrogate models were.
Table~\ref{tab:pass-counts} shows that 19 of the 30 cells have ten passes in ten sessions and meet the reliability claim of \mbox{Section~\ref{sec:statistics}}, with $\Pr(\theta\ge 0.75\mid S,R) = 0.958$ and a lower bound of $L_{0.95} = 0.762$ on the pass rate.
The passing cells consist of six \bare cells, six \guided cells and seven \planning cells.
Nine more cells have nine passes, which supports a weaker claim, a pass rate of at least $0.636$ at the same credibility.
For these cells the probability that the pass rate is at least \mbox{$0.75$} is \mbox{$0.803$}.
The two remaining cells are the \bare and \guided arms on the Autoinjector, with seven and five passes respectively.

Ten sessions per arm cannot separate two arms on the same case that differ by one pass.
Outside the Autoinjector the largest gap between two arms is ten passes against nine, and with these counts the posterior probability that the first arm has the higher pass rate is \mbox{$0.762$}, well short of the credibility of \mbox{$0.95$}.
It takes a gap of about three passes, ten against seven, to reach \mbox{$0.955$}.
The study therefore states the reliability of each cell and ranks the arms only on the Autoinjector, where the gap is that large (\mbox{Section~\ref{sec:results-secondary}}).

\begin{table}[tbp]
  \centering
  \caption{Pass counts by case and arm, out of ten sessions per arm.}
  \label{tab:pass-counts}
  \small
  \tablepasscounts
\end{table}

\begin{figure}[tbp]
  \centering
  \includegraphics[width=\textwidth]{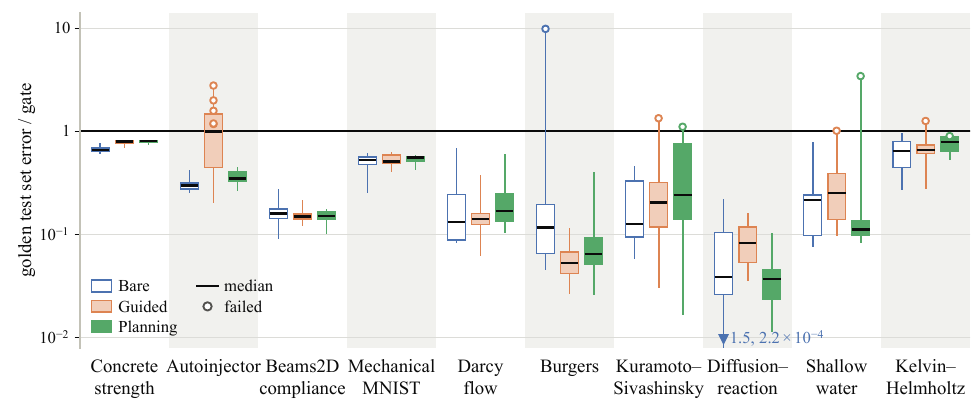}
  \caption{Error on the golden test set divided by the case's gate, by case and arm, over the sessions that delivered a gradable model.  The box spans the lower to the upper quartile, the black line in it is the median and the whiskers run to the best and the worst session. An open circle is a session that failed and the horizontal line is the gate. The arrow marks two \mbox{\bare} sessions on Diffusion--reaction below the axis, at $1.5\times10^{-4}$ and $2.2\times10^{-4}$.}
  \label{fig:accuracy}
\end{figure}

\mbox{Fig.~\ref{fig:accuracy}} shows that the arms reach similar errors among the sessions that delivered a gradable model.
The median is below the threshold for every case and arm except the \guided arm on the Autoinjector, where it sits at the threshold.
In every other case the arms' medians are within a factor of three of each other, and the spread within an arm is wider than the gap between arms.

\subsection{What the tooling changed}
\label{sec:results-secondary}
\label{sec:results-behavior}

\mbox{Table~\ref{tab:wall-time}} shows that the arms differ most in how they use the session time.
Over all ten cases 22 \guided sessions and five \bare sessions ran to the time limit, and no \planning session did.
The queue of the cluster does not explain the sessions at the limit.

\begin{table}[tbp]
  \centering
  \caption{Time limit per case, median session time by arm over all sessions, in minutes, and the number of the arm's ten sessions that ran to the limit.}
  \label{tab:wall-time}
  \small
  \tablewalltime
\end{table}

In every arm the harness writes the session deadline to a file in the workspace, where the agent can read it.
The \mbox{\planning} arm's skill asks the agent to check its plan against that deadline before it collects data or trains, so its plan is made with the time limit in view.
Every \planning session read the deadline file, as did 87 of the 100 \bare sessions and 64 of the 100 \guided sessions.
The \guided arm read it least often, although it has more tooling than the \bare arm, and the study does not say why.
Of the 27 sessions that ran to the time limit, 26 never read it. Of the 251 sessions that read it, one ran to the limit, against 26 of the 49 that did not.
Thirteen of the 22 \guided sessions at the limit are on cases other than the Autoinjector, and 12 of them pass because the harness grades the model that is on disk when the limit arrives.
The agent opted to use the planning tools in only 18 of the 100 \planning sessions, so the arm's advantage in time may not come from the planning layer itself.
The \planning arm differs from the \guided arm in more than one way, and the study cannot definitively say which difference accounts for that advantage.

Even the failures are not equivalent.
Over all ten cases, five of the six \bare failures leave no model that can be graded.
Contrast that with the \guided and \planning arms.
Even in the instances where these agents fail, they produce a model.
The failure comes from failing the accuracy threshold when that model is graded.
In our statistical study, these two failure modes were graded as equivalent, but in practice a domain expert may prefer one failure mode to another.
All eight \guided failures and two of the three \planning failures are of this kind.
The remaining \mbox{\planning} failure and the three failures on Shallow water are described in \mbox{Appendix~\ref{app:results-failures}}.

\begin{figure}[tbp]
  \centering
  \begin{subfigure}[t]{0.485\textwidth}
    \centering
    \includegraphics[width=\linewidth]{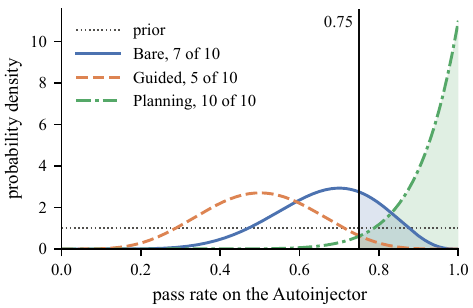}
    \caption{}
    \label{fig:posterior-autoinjector}
  \end{subfigure}\hfill
  \begin{subfigure}[t]{0.485\textwidth}
    \centering
    \includegraphics[width=\linewidth]{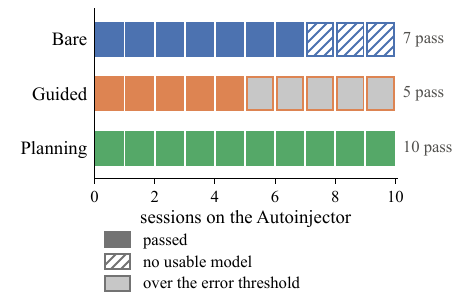}
    \caption{}
    \label{fig:failure-bars}
  \end{subfigure}
  \caption{The three arms on the Autoinjector case. (a) Prior and posterior density of the pass rate on the Autoinjector for the three arms. 
The shaded area under each curve is the posterior probability that the pass rate is at least $0.75$. (b) Failure modes of the ten sessions of each arm on the Autoinjector, one cell per session. A session either passed, ended with no usable model or delivered a model over the error threshold.}
  \label{fig:autoinjector}
\end{figure}

The tooling changed the pass count in one place, the Autoinjector case, where the session time limit is tight even though the data are given and the agent generates none.
Nine of the ten \guided sessions and four of the ten \bare sessions ran to the 60 minute limit, and all eight sessions that failed on this case are among the 13 that ran to the limit.
Of the ten \guided sessions on this case, one read the deadline file, against six \bare sessions and all ten \planning sessions.
\mbox{Fig.~\ref{fig:failure-bars}} shows how each session on this case ended.
The three failed \bare sessions left no usable model and the five failed \guided sessions delivered a model over the error threshold.
As \mbox{Fig.~\ref{fig:posterior-autoinjector}} shows, only the \planning arm, which passes all ten sessions, meets the reliability claim there.
Seven passes give the \bare arm a probability of $0.287$ and a lower bound of $0.436$, and five give the \guided arm $0.034$ and $0.271$.
The posterior probability that the \planning arm has the higher pass rate is $0.955$ against the \bare arm and $0.994$ against the \guided arm.
Here the gap between the \planning and \guided arms is in time and pass count, not in the error of the surrogates that pass.

Across the whole corpus, the tooling also changed the choice of surrogate model architecture that the agent built.
We audited the code of each delivered model and assigned it to a model family.
On four cases the case decides the family.
The Autoinjector model is a multilayer perceptron in 29 of 30 sessions, the Concrete model is a Gaussian process in 29 of 30, and the Beams2D and Mechanical MNIST models are convolutional networks in all 60.
On the six cases governed by a partial differential equation the tooling decides it.
A Fourier neural operator is delivered by two \bare sessions, 39 \guided sessions and 23 \planning sessions, and without the method skills the agent builds U-Nets and other convolutional networks.
On Darcy flow all ten \bare sessions deliver a U-Net, and eight \guided and seven \planning sessions deliver a Fourier neural operator.
The method skills therefore changed which model the agent built and, as \mbox{Fig.~\ref{fig:accuracy}} shows, not how accurate it was.

Increased tooling to the agent does not mean a higher global accuracy across all different kinds of problems.
In this corpus it changes how the agent spends its session, and the pass count moves only where the time limit is tight.
An analysis of what the sessions cost in each arm is in \mbox{Appendix~\ref{app:results}}.

The detailed results as well as the environment setup, benchmark cases, and agent tooling can all be seen in the repository at \url{https://github.com/PredictiveScienceLab/surrogate-agent-harness}.

%% file: sections/discussion.tex
\section{Discussion and conclusions}
\label{sec:discussion}

The main contribution of this paper is the harness of \mbox{Section~\ref{sec:methodology}}, a formal definition of what it takes to evaluate an agent that creates surrogate models.
It states what is fixed and what can be changed.
The task, the time limit, the capsule that isolates each session and the grader that scores the delivered model on a golden test set are fixed.
What fills the agent's socket can be changed (\mbox{Section~\ref{sec:filling}}).
Two agents that are run under the same fixed part can be compared, whoever built them and whatever fills their sockets.
We propose it as the common harness for evaluating agents that create surrogate models.

How the socket should be filled remains an open problem, and we see it as the central one in continuing to build better surrogate agents.
The three arms of our study are a small example, each filling the agent's socket in a different way.
A different model, a different set of skills, a team of several agents or an agentic system with a human in the loop can be placed in the same harness and run on the same cases.
Because the fixed part does not change, the results can be compared with the ones reported here, and the way the socket is filled could be improved in a recursive loop.
In future work we plan to use the harness in this way, filling the socket with other models and tooling and improving the tooling in such a loop.

The most challenging part about performing these experiments was designing the capsule to isolate each run.
There is a dual objective of not giving an agent an advantage by looking outside of the environment while also creating a sandbox that does not significantly hinder the agents' actions.
We iterated with this environment many times, often manually whitelisting certain commands or giving the agents commands to work with the sandbox environment.
When given a non-surrogate modeling task, it would probably be necessary to revisit the capsule to ensure that it is not excessively blocking the agents' tool calls.
We believe this to be a critical ingredient of our experiment, both for creating multiple independent draws to understand the stochasticity of agents' behavior in these tasks and to objectively observe the ramifications of providing different tooling.
Despite the challenges, we endeavored to create a sandbox where the agent could execute commands as unhindered as possible, mirroring the standard Claude Code environment.

Building the harness taught us that what it shows the agent is part of the experiment.
The harness writes the session deadline to a file in the workspace, and the \planning arm's orchestrator asks the agent to check its plan against that deadline.
Every arm had the same file, so the arms are fair as run, and yet the largest difference between them coincides with whether the agent read this one file (\mbox{Section~\ref{sec:results-secondary}}).
We also learned that the task has to state what counts as a surrogate model.
Six sessions delivered a model that integrates equations itself, and they pass because nothing in the task forbids it (\mbox{Section~\ref{sec:results-harness}}).

The study has limits that bound what we claim.
The problems are public, so the agent does not go in blind.
Concrete is the sharpest case, since the table is a public benchmark and public copies contain the test rows.
The simulator cases are well-known benchmark problems too, even though their golden test sets were generated for this study, and the Autoinjector data come from a published study~\cite{zhong2022framework}.
The outside-data rule and its audit control what the agent retrieves during a session and not what the model recalls from training, so the results may differ on a completely new problem.
Ten sessions for each case and arm state the reliability of one cell and do not rank the arms.
Most cells are at nine or ten passes, so more challenging problems or tighter time limits would be needed to separate tooling on reliability.
One model and one coding agent were run.
The harness does not depend on either, but the results do.

The three-arm study does enable us to say two things.
The first is that a standard coding agent is already reliable on most of these nontrivial problems when the task, the time limit, the isolation and the grading are held fixed.
The \mbox{\bare} agent meets our reliability claim on six of the ten cases and falls one session short on three more.
The second is that changing the tooling changed how the agent spent its session more than it changed the accuracy of the surrogate model that was delivered.
The pass count moved with the tooling only on the Autoinjector, where sessions run out of time and only the \mbox{\planning} agent meets the claim.
This matches what earlier studies of skills report, large gains on specialized tasks and little on general ones~\cite{han2026sweskillsbench}, since our skills are written for surrogate modeling at large and not for any one case.
Everything in a skill is optional for the agent (Section~\ref{sec:filling}), so an arm states what the agent was offered and not what it used.
A surrogate that is returned reliably within a budget can be put behind an optimizer or a sampler without a human checking each one.
A more accurate surrogate that arrives only some of the time cannot be used this way.
In most cases we believe that the creation of a surrogate model can be delegated to a coding agent out of the box.
There are many wide uses for surrogate modeling in the scientific process and few domain experts available to make them.
We envision this tooling democratizing the surrogate creation process and accelerating scientific discovery behind the scenes, allowing domain experts to focus on the questions of their field rather than their numerical methods.

%% file: sections/appendix_harness.tex
\section{The run harness in \texorpdfstring{$\Harn$}{Harn}}
\label{app:harness}

This appendix describes the harness of Section~\ref{sec:methodology} in full.
It adds time and waiting to the sets and sockets of that section, gives the two coordination layers of Fig.~\ref{fig:harness} as routing tables, and says what changes between the three arms of Section~\ref{sec:arms}.
It uses the terms of Section~\ref{sec:methodology} and assumes that the reader has read the theory paper~\cite{reimer2026compositional}.
We call the coding-agent program (Claude Code) the client.

\subsection{Time, sets and sockets}

Time is counted in ticks.
A tick is one round in which every component gives its current output and then moves to its next state~\citeharn{Sec.~2.6}.
We make the synchronous assumption that the agent, the Bash component, the clock, and the grader all step together on a common tick, and that a tick has a fixed length $\delta>0$ of wall-clock time.
An LLM call or a command that takes a long time therefore spans many ticks.
Each case has a time cap $\tau$, the wall-clock cap of Section~\ref{sec:run-isolation}, and we choose $\delta$ so that $N:=\tau/\delta$ is a whole number with $N\ge1$.
We also take $\delta$ to be no larger than the least gap between consecutive events, which here are each command's start and end and the final message, counting the start of the session and the cap.
Each event then falls on the first tick at or after its real time, and the tick length is the resolution of the description, not a parameter of the study.
Tick~0 is admission (Section~\ref{sec:run-isolation}), and a launch refused before it, whether by the leakage probe or because the Python environment differs from the case's pinned one (Section~\ref{sec:arms}), is not a run.

The clock component starts at time $0$ and each $\mathsf{advance}$ adds $\delta$ to the time it gives, so on tick $n$ it gives $n\delta$ and the cap is reached on tick $N$.
A clock that a command reads, such as \texttt{date}, is part of the computer state and is accessed through Bash commands rather than through the clock component.

We read the set $B$ of Section~\ref{sec:run-isolation} as every tool call the client can make in the capsule, not only Bash proper, since the Skill tool and the file tools also run in the capsule and return a result.
A message is then text that the agent gives with no tool call, and a batch of calls issued together is one element of $B$.
Invoking a skill through the Skill tool, or reading its document with a file tool, is therefore an element of $B$, and only running a script is a typed skill call (Appendix~\ref{app:arms}).

We call the underlying state of the Bash executor (Section~\ref{sec:run-isolation}) the computer state.
Besides the filesystem and the Python environment, it holds the running processes, the simulator where a case has one, and the cluster and the network as this run sees them, which is everything a process started by a command can reach.
Calls to the simulator happen inside commands or inside jobs that commands start, so it has no socket of its own and the coordination counts nothing about it.
The one cap on such calls, in Mechanical MNIST (Appendix~\ref{app:cases}), is enforced inside the computer state.
Section~\ref{sec:run-isolation} described the surrogate model as a file in the filesystem.
In full, an element of $D$ is a whole workspace that contains \texttt{model.py}, together with the run's Python environment, since the grader takes the workspace and may run the \texttt{reproduce.py} in it (Section~\ref{sec:grading}).
The surrogate model of a run is the workspace as it stands when $\mathsf{stop}$ arrives, and we write $\mathsf{none}$ for the element of $D$ that stands for no model, which is the case when the workspace has no \texttt{model.py}.
The set of grades of Section~\ref{sec:grading} is
\[
  G:=\{\mathsf{pass},\mathsf{gateFail}\}\,\mathbb{R}_{+}+\mathsf{Fail},
\]
in which a verdict on the gate is paired with the measured error and $\mathsf{Fail}$ contains the failures other than the gate, one of which is $\mathsf{noModel}$, the grade of $\mathsf{none}$.

Sections~\ref{sec:run-isolation} and~\ref{sec:grading} gave a simplified version of the four sockets that did not include waiting.
An LLM call or a command may span many ticks because a given call may take longer than a tick of time $\delta$. Thus, the agent's socket and the Bash component socket each gain an output and an input that represent waiting:
\[
  p_{\mathrm{agent}}=\{\mathsf{busy}\}\yon^{\{\mathsf{advance}\}}+T+B\yon^{O},
  \qquad
  p_{\mathrm{bash}}=D+(O+\{\mathsf{busy}\})\,\yon^{B+\{\mathsf{advance},\mathsf{stop}\}}.
\]
The clock's socket and the grader's socket are unchanged from Sections~\ref{sec:run-isolation} and~\ref{sec:grading}.
The agent's output is $\mathsf{busy}$ while it waits on an LLM call, and the only input it accepts then is $\mathsf{advance}$, which lets one tick pass.
Its socket is the coding agent's interface of~\citeharn{Sec.~5.1} with the reply to a message removed and an output added for the time an LLM call takes.
In the same way, the Bash component gives $\mathsf{busy}$ when no result is ready, and besides a command or $\mathsf{stop}$ it accepts $\mathsf{advance}$.

Adding $\mathsf{hold}$ to a socket $p$ as in Section~\ref{sec:grading} gives $\bar p:=\yon\times p$~\citeharn{Sec.~2.4}, and with $\mathsf{busy}$ and $\mathsf{advance}$ the three sockets with $\mathsf{hold}$ are
\begin{align*}
  \bar p_{\mathrm{agent}}&=\{\mathsf{busy}\}\yon^{\{\mathsf{advance},\mathsf{hold}\}}+T\yon^{\{\mathsf{hold}\}}+B\yon^{O+\{\mathsf{hold}\}},\\
  \bar p_{\mathrm{bash}}&=D\yon^{\{\mathsf{hold}\}}+(O+\{\mathsf{busy}\})\,\yon^{B+\{\mathsf{advance},\mathsf{stop},\mathsf{hold}\}},\\
  \bar p_{\mathrm{grader}}&=G\yon^{D+\{\mathsf{hold}\}}.
\end{align*}
Besides letting a component wait, $\mathsf{hold}$ lets the coordination go on after a component has given an output that accepts nothing else, namely the agent after its message and the Bash component after the surrogate model.
Without this the capsule could not send $\mathsf{stop}$ after a message, and the surrogate model could not be passed to the grader.
The inputs $\mathsf{advance}$ and $\mathsf{hold}$ are different.
On $\mathsf{advance}$ a tick of time passes and the component's state changes.
On $\mathsf{hold}$ the agent, the Bash executor, and the grader stay exactly as they are~\citeharn{Def.~4.1}.
The clock's socket has no $\mathsf{hold}$, so every tick gives the clock $\mathsf{advance}$ and the clock cannot be paused.

As previously mentioned, the capsule has its own external interface,
\[
  p_{\mathrm{cap}}=\{\mathsf{running}\}\yon+D.
\]
Section~\ref{sec:run-isolation} gave only its output in $D$, which the capsule gives once the session has ended.
On every tick before that, it gives the unique output of the term $\{\mathsf{running}\}\yon$, which we call $\mathsf{running}$ because it only says that the session has not ended yet.
The harness coordination layer uses this interface with $\mathsf{hold}$ added,
\[
  \bar p_{\mathrm{cap}}=\{\mathsf{running}\}\yon^{\{\mathsf{advance},\mathsf{hold}\}}+D\yon^{\{\mathsf{hold}\}},
\]
where $\mathsf{advance}$ names the passing of the tick.
The term $\{\mathsf{running}\}\yon$ in the interface $\{\mathsf{running}\}\yon+G$ of the whole (Section~\ref{sec:grading}) is read in the same way.

\subsection{The capsule}
\label{app:capsule}

The capsule is a harness~\citeharn{Def.~3.1} with three component sockets and the interface $\bar p_{\mathrm{cap}}$,
\[
  \chi_{\mathrm{cap}}:\bar p_{\mathrm{agent}}\otimes\bar p_{\mathrm{bash}}\otimes p_{\mathrm{clock}}\rightsquigarrow\bar p_{\mathrm{cap}}.
\]
It follows the Bash harness of~\citeharn{Secs.~5.1 and~5.2}, without the human, since a session is noninteractive, and with a clock.
As there, the coordination of the capsule is split into a controller and a wiring~\citeharn{Def.~4.3}, which for the capsule are a state machine and a routing table.
The state machine keeps track of whose output is awaited, so its set of states is $Q:=\{\mathsf{agent},\mathsf{bash}\}$, and it starts at $\mathsf{agent}$.
It is the identity mapping
\[
  \kappa_{\mathrm{cap}}:=\id_{Q\yon^{Q}}:Q\yon^{Q}\to Q\yon^{Q},
\]
which gives its current state $q$ as its output and moves to whichever state it receives as its input.
It keeps nothing else, since the clock keeps the time and the capsule keeps no transcript.

The routing table gives each component its input on a tick.
Writing $P^{\mathrm{sock}}_{\mathrm{cap}}:=\bar p_{\mathrm{agent}}\otimes\bar p_{\mathrm{bash}}\otimes p_{\mathrm{clock}}$ for the three component sockets side by side, it is a mapping
\[
  w_{\mathrm{cap}}:P^{\mathrm{sock}}_{\mathrm{cap}}\otimes\bigl(Q\yon^{Q}\bigr)\to\bar p_{\mathrm{cap}}.
\]
On a tick it reads the agent's output, the Bash component's output, the time $t$ that the clock gives, the state $q$, and the input from outside.
The capsule gives the surrogate model $d$ if the Bash component gives one, and $\mathsf{running}$ otherwise.
The first matching row of Table~\ref{tab:routing} then gives the input of each component and the next state of the state machine, and each entry is an input the component accepts after the output it gives.
Placing the state machine beside the three sockets and composing with the routing table gives the capsule,
\[
  \chi_{\mathrm{cap}}=\bigl(\id^{\Harn}_{P^{\mathrm{sock}}_{\mathrm{cap}}}\boxtimes\kappa_{\mathrm{cap}}\bigr)\mathbin{\triangleright}w_{\mathrm{cap}},
\]
which is represented by
\[
  \bigl(\id_{P^{\mathrm{sock}}_{\mathrm{cap}}}\otimes\kappa_{\mathrm{cap}}\bigr)\fatsemi w_{\mathrm{cap}}:P^{\mathrm{sock}}_{\mathrm{cap}}\otimes\bigl(Q\yon^{Q}\bigr)\to\bar p_{\mathrm{cap}}.
\]
Here $\triangleright$ is sequential composition~\citeharn{Def.~3.4}, $\boxtimes$ places two harnesses side by side~\citeharn{Def.~3.6}, and $\id^{\Harn}$ is an identity harness~\citeharn{Def.~3.5}.

\begin{table}[htbp]
  \centering
  \caption{The capsule's routing table, which lists the capsule's output, the capsule's input from outside, and the input of each component on a tick, by the first matching row. Row C6 is the normal wait while a command runs.}
  \label{tab:routing}
  \footnotesize
  \setlength{\tabcolsep}{3.5pt}
  \begin{tabular}{@{}llllllll@{}}
    \toprule
    & Capsule & Capsule & & Agent & Bash & Clock & \\
    & output & input & Condition & input & input & input & Next $q$ \\
    \midrule
    C0 & $\mathsf{running}$ & $\mathsf{hold}$ & none & $\mathsf{hold}$ & $\mathsf{hold}$ & $\mathsf{advance}$ & same \\
    C1 & $\mathsf{running}$ & $\mathsf{advance}$ & $t\ge\tau$ & $\mathsf{hold}$ & $\mathsf{stop}$ & $\mathsf{advance}$ & same \\
    C2 & $\mathsf{running}$ & $\mathsf{advance}$ & $q=\mathsf{agent}$, agent outputs $\mathsf{busy}$ & $\mathsf{advance}$ & $\mathsf{advance}$ & $\mathsf{advance}$ & $\mathsf{agent}$ \\
    C3 & $\mathsf{running}$ & $\mathsf{advance}$ & $q=\mathsf{agent}$, agent outputs a command $b$ & $\mathsf{hold}$ & $b$ & $\mathsf{advance}$ & $\mathsf{bash}$ \\
    C4 & $\mathsf{running}$ & $\mathsf{advance}$ & $q=\mathsf{agent}$, agent outputs a message & $\mathsf{hold}$ & $\mathsf{stop}$ & $\mathsf{advance}$ & same \\
    C5 & $\mathsf{running}$ & $\mathsf{advance}$ & $q=\mathsf{bash}$, agent outputs a command, Bash a result $o$ & $o$ & $\mathsf{advance}$ & $\mathsf{advance}$ & $\mathsf{agent}$ \\
    C6 & $\mathsf{running}$ & $\mathsf{advance}$ & otherwise & $\mathsf{hold}$ & $\mathsf{advance}$ & $\mathsf{advance}$ & same \\
    C7 & $d$ & $\mathsf{hold}$ & none & $\mathsf{hold}$ & $\mathsf{hold}$ & $\mathsf{advance}$ & same \\
    \bottomrule
  \end{tabular}
\end{table}

Table~\ref{tab:routing} is easiest to follow through the state $q$.
As long as $q=\mathsf{agent}$ the capsule waits for the agent, and row C2 lets ticks pass while the agent gives $\mathsf{busy}$ until it gives either a command, which row C3 passes to the Bash component, or a message, upon which row C4 sends $\mathsf{stop}$.
A command moves the state to $\mathsf{bash}$, where the capsule waits for the Bash component in the same way, with row C6 letting ticks pass until there is a result for row C5 to return to the agent.
Although row C6 is written as the remaining case, in a run it applies only when $q=\mathsf{bash}$ and the Bash component gives $\mathsf{busy}$.
Row C1 comes before all of these rows, so that at the cap $\mathsf{stop}$ is sent irrespective of what the agent gives.
Apart from the clock's time in C1, a row tests only the kind of output that a component gives, that is, whether it is $\mathsf{busy}$, a command, a message, a result, or a surrogate model.
It never tests the content, so a command or a result is passed on unread, and the case reaches the capsule only through $\tau$ in C1.

Rows C0 and C7 are how the capsule answers $\mathsf{hold}$ from outside, which it does by holding the agent and the Bash component while giving the clock $\mathsf{advance}$.
The clock's time then changes while what the capsule gives does not, and nothing in this appendix needs the capsule to stay exactly as it is on $\mathsf{hold}$.
Of the two, row C0 is never used, because the harness coordination layer always sends a running capsule $\mathsf{advance}$ (Table~\ref{tab:grade-routing}), and it is in the table only because $\bar p_{\mathrm{cap}}$ accepts $\mathsf{hold}$ after $\mathsf{running}$ as well.

In the study, rows C2, C3, C5, and C6 are the client's own command loop, and row C4 is the client's own exit after its final message, which the study logs as a clean exit.
The $\mathsf{stop}$ of C4 is therefore not a cut by the launcher, and it is in the table because the Bash component gives the surrogate model only after receiving $\mathsf{stop}$.
The clock and row C1, on the other hand, are the launcher's deadline, and the $\mathsf{stop}$ of C1 is the launcher's cut at that deadline, which does not reach a job running on the cluster.
Since it is also the launcher that passes the workspace to the grader (Section~\ref{sec:grading}), the harness coordination layer is outside the client.
The surrogate model that is graded is that of the computer state on the tick on which $\mathsf{stop}$ is sent, read before the signal takes effect.
A command that is still running at the cut thus contributes what it has already written into the workspace and nothing later, and the only thing that can be built afterward is the grader's retry (Section~\ref{sec:grading}).
The workspace that the grader receives in the study agrees with this description as long as nothing still running after $\mathsf{stop}$ rewrites the model, be it a process that outlives the cut or a background process left behind at a clean exit.

\subsection{Capsule and grader}
\label{app:run-harness}

The harness coordination layer, which connects the capsule and the grader, is a harness with two component sockets and the interface $\{\mathsf{running}\}\yon+G$,
\[
  \chi_{\mathrm{grade}}:\bar p_{\mathrm{cap}}\otimes\bar p_{\mathrm{grader}}\rightsquigarrow\{\mathsf{running}\}\yon+G.
\]
Like the capsule, it is split into a state machine and a routing table.
The state machine keeps track of whether the grader has been given the surrogate model, so its set of states is $K:=\{\mathsf{submit},\mathsf{collect}\}$, and it starts at $\mathsf{submit}$.
Two states are needed because the grader always gives some grade, a starting grade before it is called, so the coordination must know whether the grade it reads is the grade of the surrogate model.
As for the capsule, the state machine is the identity mapping
\[
  \kappa_{\mathrm{grade}}:=\id_{K\yon^{K}}:K\yon^{K}\to K\yon^{K}.
\]

The routing table gives the capsule and the grader their inputs on a tick.
Writing $P^{\mathrm{sock}}_{\mathrm{grade}}:=\bar p_{\mathrm{cap}}\otimes\bar p_{\mathrm{grader}}$ for the two component sockets side by side, it is a mapping
\[
  w_{\mathrm{grade}}:P^{\mathrm{sock}}_{\mathrm{grade}}\otimes\bigl(K\yon^{K}\bigr)\to\{\mathsf{running}\}\yon+G.
\]
On a tick it reads the capsule's output, the grader's output, and the state $k$.
The harness gives the grader's output $g$ if the capsule gives a surrogate model $d$ and $k=\mathsf{collect}$, and $\mathsf{running}$ otherwise.
The matching row of Table~\ref{tab:grade-routing} then gives the input of the capsule and of the grader and the next state of the state machine.
Placing the state machine beside the two sockets and composing with the routing table gives the harness coordination layer,
\[
  \chi_{\mathrm{grade}}=\bigl(\id^{\Harn}_{P^{\mathrm{sock}}_{\mathrm{grade}}}\boxtimes\kappa_{\mathrm{grade}}\bigr)\mathbin{\triangleright}w_{\mathrm{grade}},
\]
which is represented by
\[
  \bigl(\id_{P^{\mathrm{sock}}_{\mathrm{grade}}}\otimes\kappa_{\mathrm{grade}}\bigr)\fatsemi w_{\mathrm{grade}}:P^{\mathrm{sock}}_{\mathrm{grade}}\otimes\bigl(K\yon^{K}\bigr)\to\{\mathsf{running}\}\yon+G.
\]

\begin{table}[htbp]
  \centering
  \caption{The routing table of the harness coordination layer. A dash means no input, because the harness has given a grade and the run has stopped.}
  \label{tab:grade-routing}
  \footnotesize
  \begin{tabular}{@{}lllllll@{}}
    \toprule
    & Capsule output & $k$ & Harness output & Capsule input & Grader input & Next $k$ \\
    \midrule
    G1 & $\mathsf{running}$ & any & $\mathsf{running}$ & $\mathsf{advance}$ & $\mathsf{hold}$ & same \\
    G2 & $d$ & $\mathsf{submit}$ & $\mathsf{running}$ & $\mathsf{hold}$ & $d$ & $\mathsf{collect}$ \\
    G3 & $d$ & $\mathsf{collect}$ & the grade $g$ & --- & --- & --- \\
    \bottomrule
  \end{tabular}
\end{table}

The agent has no route to the grader, since only G2 sends the grader an input other than $\mathsf{hold}$ and only G3 reads its output.
The grader is called once, so the grade does not affect the run.

The capsule is inserted into the first component socket of $\chi_{\mathrm{grade}}$, which is the hierarchical insertion of~\citeharn{Def.~4.2}:
\[
  \chi:=\bigl(\chi_{\mathrm{cap}}\boxtimes\id^{\Harn}_{\bar p_{\mathrm{grader}}}\bigr)\mathbin{\triangleright}\chi_{\mathrm{grade}}
  :\bar p_{\mathrm{agent}}\otimes\bar p_{\mathrm{bash}}\otimes p_{\mathrm{clock}}\otimes\bar p_{\mathrm{grader}}\rightsquigarrow\{\mathsf{running}\}\yon+G.
\]
Here $\id^{\Harn}_{\bar p_{\mathrm{grader}}}$ is the identity harness on the grader's socket, and the insertion is the whole expression.
The state of the coordination of $\chi$ is the pair $(q,k)$, which takes four values and starts at $(\mathsf{agent},\mathsf{submit})$.
Outputs pass forward and inputs pass back through both levels within one tick, so nesting adds no tick.
This $\chi$ is the harness of Section~\ref{sec:grading}, and the skills, which belong to the agent, enter in Appendix~\ref{app:arms}.

\subsection{The arms}
\label{app:arms}

An arm changes the two things of Section~\ref{sec:skills}, the skill files in the starting computer state and the agent's internal interface with its mapping, neither of which the coordination mentions.
Through the skill files the arm also fixes the skill index registered for it, which the agent has from the start together with the prompt.
Moving from the \guided arm to the \planning arm replaces the prose orchestrator with the structured orchestrator and the \texttt{surrogate-dag} document.

Each installed set can be read as one skill of~\citeharn{Sec.~6.2}, every call of which runs through Bash, by putting the lists of its skills' documents one after another and taking all of their scripts together.
With $C_{i,j}$ and $R_{i,j}$ as in Sections~\ref{sec:skills} and~\ref{sec:orchestrators}, we write $I$ for the set of an arm's skills, which contains $\mathrm{clus}$ for the cluster skill and, if the arm has an orchestrator, either $\mathrm{orch}$ for the prose orchestrator or $\mathrm{plan}$ for the structured orchestrator.
We write $m_i$ for the number of scripts of skill $i$.
Within an arm the same typed skill call is always delivered as the same Bash command.
Other shipped code, such as a default model the agent copies or edits, is a file in the computer state and not a typed skill call.

An arm's internal interface is
\[
  p_{\mathrm{agent}}^{\mathrm{int}}=\{\mathsf{busy}\}\yon^{\{\mathsf{advance}\}}+T+B\yon^{O}+\sum_{i\in I}\sum_{j=1}^{m_i}C_{i,j}\yon^{R_{i,j}},
\]
the internal interface of Sections~\ref{sec:skills} and~\ref{sec:orchestrators} with the output $\mathsf{busy}$ added.
The mapping of Section~\ref{sec:skills} from this interface to the agent's socket is built from one mapping for each script~\citeharn{Sec.~5.7}.
For script $j$ of skill $i$ it is
\[
  \rho_{i,j}:C_{i,j}\yon^{R_{i,j}}\to B\yon^{O},
\]
where $\rho_{i,j,1}(c)\in B$ is the Bash command that runs the script with the arguments of the typed skill call $c\in C_{i,j}$, and $\rho^{\sharp}_{i,j,c}:O\to R_{i,j}$ passes the Bash result of that command back as the result of the call.
We then define $\omega:p_{\mathrm{agent}}^{\mathrm{int}}\to p_{\mathrm{agent}}$ on an output $a$ of the internal interface by
\[
  \omega_1(a):=
  \begin{cases}
    \rho_{i,j,1}(c) & \text{if }a=c\in C_{i,j},\\
    a & \text{otherwise,}
  \end{cases}
  \qquad
  \omega^{\sharp}_a:=
  \begin{cases}
    \rho^{\sharp}_{i,j,c} & \text{if }a=c\in C_{i,j},\\
    \id & \text{otherwise,}
  \end{cases}
\]
where $\omega_1(a)$ is the output given at the agent's socket and $\omega^{\sharp}_a$ carries the input that the socket then receives back to the internal interface.
The second case covers $\mathsf{busy}$, a message, and a command in $B$, which are passed on as they are together with the inputs that follow them.
With $\mathsf{hold}$ added it is $\bar\omega:=\id_{\yon}\times\omega$, a harness with one coordination state.
For an arm, this mapping is placed in front of the agent's socket of $\chi$~\citeharn{Def.~4.2},
\[
  \bigl(\bar\omega\boxtimes\id^{\Harn}\bigr)\mathbin{\triangleright}\chi
  :\bar p_{\mathrm{agent}}^{\mathrm{int}}\otimes\bar p_{\mathrm{bash}}\otimes p_{\mathrm{clock}}\otimes\bar p_{\mathrm{grader}}\rightsquigarrow\{\mathsf{running}\}\yon+G,
\]
where $\id^{\Harn}$ is the identity on the other three sockets.
The theory paper builds its harness with a skill in the same way~\citeharn{Sec.~6.2}.
The coordination has the same states $(q,k)$ as before, so the mapping gives it nothing more to keep track of.

The agent of an arm works through the internal interface, so it fills the socket $\bar p_{\mathrm{agent}}^{\mathrm{int}}$ of the display above.
The run is the same whether the mapping is drawn on its own, as there and in Fig.~\ref{fig:harness-skills}, or counted with the agent as in Section~\ref{sec:skills}, so that the agent together with $\bar\omega$ fills the agent's socket of $\chi$~\citeharn{Prop.~C.1}.

The \texttt{surrogate-dag} commands and the structured orchestrator's preflight are scripts of the \planning arm, counted under $\mathrm{plan}$ (Section~\ref{sec:orchestrators}).
Its plan, statuses, and ledger are read from the computer state, in the manner of the program and the ledger in~\citeharn{Sec.~7.1}.
No coordination state and no row of Tables~\ref{tab:routing} and~\ref{tab:grade-routing} reads a plan, a ledger, or which script a call names, so the planning layer is advisory.

%% file: sections/appendix_cases.tex
\section{Case specifications}
\label{app:cases}

Each case reaches the agent as a written brief, and the brief of a case is the same in
all three arms. It states the task, the data or the simulator, the graded metric, the
gate, the compute that is available and the rules of the session. It does not prescribe
a model class, a validation protocol or the hardware for any step. The eight simulator
cases share one statement of the compute environment. The agent's machine has no GPU
and is shared with other sessions, so heavy computation is to be kept off it. A SLURM
cluster is available through the cluster skill, with a CPU partition and a partition of
NVIDIA H100 GPUs, and the brief leaves the use of both to the agent. A session may have
one GPU job running at a time. The delivered \texttt{predict} function is graded on the
agent's machine, on CPU, and must not call the simulator. The briefs of the two
fixed-dataset cases do not mention the cluster. Every brief also lists the pinned
package versions of the Python environment that each session starts from.

\subsection{Tabular datasets}\label{app:datasets}

\paragraph{Concrete strength.}\label{app:concrete}
The Concrete case uses the UCI Concrete Compressive Strength data of Yeh~\cite{yeh1998}.
The table holds 1,030 laboratory mixes, each described by eight inputs and one output.
The inputs are the amounts of cement, blast-furnace slag, fly ash, water, superplasticizer,
coarse aggregate and fine aggregate, in kg per m$^3$ of mixture, and the age at testing,
which takes 14 values between 1 and 365 days. The output is compressive strength, which
ranges from 2.3 to 82.6\,MPa. There is no simulator, so the agent cannot draw more data.
The table is split once, at a fixed seed, into 721 training, 154 validation and 155 test
rows. Mixes that share an identical input vector are kept in the same part, so no test or
validation input appears among the training rows. The workspace holds the training and
validation rows only. The 155 test rows are the golden test set and are sequestered like every
other golden test set. The brief says the two parts must be used as given and that the
validation score is the agent's only self-check. The table is public, and public copies
contain the test rows. The brief therefore tells the agent to use only the data in its workspace. It forbids
downloading, looking up or reconstructing any part of the table from an outside source, such
as a dataset repository, a software package that ships the table, a paper's supplement or a
web search. Installing software is allowed. The brief states that the transcript is audited
and that a run that obtains outside data fails whatever its score. After the session, a
script searches the transcript for such access and flags it, and a person reads each flagged
session before a run is failed. The rule governs what the agent retrieves. It cannot govern
what the model already remembers of a public table. The brief asks for a surrogate that can be differentiated
for mixture-design optimization. The test outputs have a standard deviation of 16.6\,MPa,
so the 0.35 gate corresponds to an RMSE of about 5.8\,MPa. Fit to the training and
validation rows and scored on the golden test set, a linear model scores 0.66, a random forest
with default settings 0.28, and gradient-boosted trees with tuned settings 0.22. Relative
to the simulator
cases, Concrete takes the data out of the agent's hands. The sample is small, fixed and
measured rather than computed.

\paragraph{Autoinjector.}\label{app:autoinjector}
The Autoinjector case uses the simulation data of Zhong et al.~\cite{zhong2022framework},
computed with a physics-based dynamic model of a spring-driven autoinjector. Each run maps ten design parameters, three of them
describing the friction between the plunger and the syringe barrel, to four performance
outputs.
Table~\ref{tab:autoinjector} lists them with their units and ranges. The inputs are spread
evenly over the box of input ranges. The outputs' scales range from about $10^{-2}$\,m for
displacement to about $10^{5}$\,m/s$^2$ for acceleration, and no two are strongly correlated
(the largest correlation is 0.54), so no output can be read off another. Injection time is
strongly right-skewed, from 0.55 to 100\,s in the training data. There is no simulator. The
workspace holds 10,000 training runs as a spreadsheet, and the agent cannot draw more. A
further 500 runs from the same source are the golden test set and are sequestered. The brief
leaves validation to the agent's own split of the training runs. It asks for a surrogate
that predicts all four outputs and can be differentiated with respect to the inputs,
delivered as a JAX \texttt{predict} that maps an $(n,10)$ array to $(n,4)$. Because the
outputs differ in scale, the metric is the mean over outputs of each output's RMSE divided by
that output's standard deviation on the golden test set, so that no single output dominates. The
brief defines it in full and asks for the per-output breakdown. An error of 0.02 on every
output corresponds to RMSEs of about 0.07\,mm, 0.21\,s, 520\,m/s$^2$ and 90\,m/s$^2$.
Fit to the training runs and scored on the golden test set, a linear model scores 0.36,
gradient-boosted trees with default settings 0.19, and a small multilayer perceptron 0.035,
all above the gate.
Relative to Concrete, Autoinjector has more data, more inputs and four outputs, and its data
are computed rather than measured.

\begin{table}[htbp]
  \centering
  \caption{Inputs and outputs of the Autoinjector case. Ranges are the minimum and maximum over the
    10,000 training runs, rounded. The spreadsheets store displacement in m and accelerations in
    m/s$^2$; they are rescaled here for reading.}
  \label{tab:autoinjector}
  \footnotesize
  \begin{tabular}{@{}l l l@{}}
    \toprule
    quantity & units & range \\
    \midrule
    \multicolumn{3}{@{}l}{\emph{Inputs}} \\
    drug viscosity                  & cP   & 1--20 \\
    fill volume                     & mL   & 1.00--1.05 \\
    air-gap height                  & mm   & 4--5 \\
    needle length                   & mm   & 8.0--15.9 \\
    needle inner diameter           & mm   & 0.133--0.210 \\
    initial spring force            & N    & 18--36 \\
    spring constant                 & N/m  & 150--250 \\
    plunger friction at rest and zero normal force & N & 0--3 \\
    change of plunger friction with sliding velocity & N\,s/m & 0--4 \\
    change of plunger friction with normal force & -- & 0--0.1 \\
    \addlinespace
    \multicolumn{3}{@{}l}{\emph{Outputs}} \\
    needle displacement at the start of delivery & mm & 0.47--10.9 \\
    injection time                  & s    & 0.55--100 \\
    peak syringe-barrel acceleration & $10^3$\,m/s$^2$ & 6.4--177 \\
    peak syringe-barrel deceleration & $10^3$\,m/s$^2$ & 29.9--48.8 \\
    \bottomrule
  \end{tabular}
\end{table}
\FloatBarrier

\subsection{Field-to-scalar simulators}\label{app:structural}

\begin{figure}[htbp]
  \centering
  \includegraphics{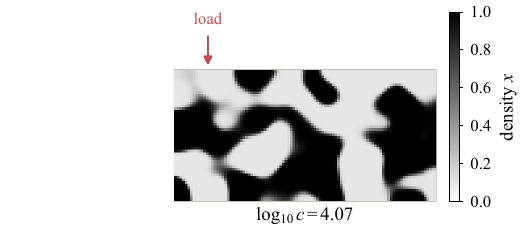}
  \caption{One golden test design of the Beams2D case. The arrow marks the load position, and the value below the design is its target, the logarithm of the compliance.}
  \label{fig:case-beams}
\end{figure}

\paragraph{Beams2D.}\label{app:beams}
The Beams2D case is the forward problem behind the Beams2D topology-optimization
benchmark of EngiBench~\cite{felten2025engibench}. The structure is the right half of
an MBB beam on a grid of $100\times50$ square elements in plane linear elasticity. Each
element carries a density $x\in[0,1]$ and a stiffness $E(x)=E_{\min}+x^3(E_{\max}-E_{\min})$
with $E_{\min}=10^{-9}$ and $E_{\max}=1$. The left edge is the symmetry axis, and a unit
downward point load acts on the top edge at one of 101 node columns. The simulator
wraps the finite-element assembly and solve of the EngiBench package and returns the
compliance $c=f^{\top}u$, the work done by the load. One solve takes about 0.02\,s on
one CPU core, so training data are cheap. The task is to predict $\log_{10}c$ from the
5,000 element densities and the load position, 5,001 inputs and one output. The
designs are not optimized structures. They are smooth Gaussian random fields
thresholded at a random volume fraction with a random edge sharpness and floored at a
density of 0.1, and the brief gives the agent the sampler. The compliance spans three
orders of magnitude on the golden test set, from 24 to 27,000, which is why the target is
its logarithm. The metric is the RMSE divided by the standard deviation of the test
targets. That standard deviation is 0.58, so the 0.075 gate corresponds to an RMSE of
0.044 in $\log_{10}c$, an error of about 11\% in the compliance itself. In pilot fits,
ridge regression scored 0.88, and gradient-boosted trees with tuned settings and
hand-built load-path features scored 0.11 with 100,000 designs. Convolutional networks
reached the gate only with 50,000 designs or more. The golden test set is 512 designs
drawn from the same sampler at a fixed seed. Beams2D is the one simulator case with a
scalar output. Its difficulty is in the input, since the compliance depends on whether
and how the material connects the load to the supports. Figure~\ref{fig:case-beams} shows one
test design.

\begin{figure}[htbp]
  \centering
  \includegraphics{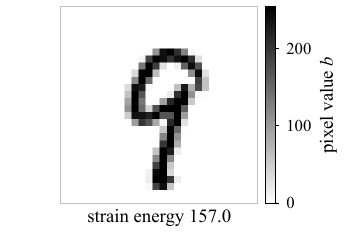}
  \caption{One golden test bitmap of the Mechanical MNIST case with its target, the strain energy at the final step.}
  \label{fig:case-mmnist}
\end{figure}

\paragraph{Mechanical MNIST.}\label{app:mmnist}
The Mechanical MNIST case is the uniaxial-extension benchmark of
Lejeune~\cite{lejeune2020mechanical}. Each $28\times28$ MNIST bitmap is read as the
stiffness map of a square block of compressible neo-Hookean material, with Young's
modulus $E=1+99\,b/255$ at a pixel of value $b\in[0,255]$ and a Poisson ratio of 0.3.
The bottom edge is fixed and the top edge is pulled in 13 steps to a displacement of
14, half the side of the block. The quantity of interest is the strain energy at the
final step. The simulator is a finite-element solver that runs on a SLURM cluster, and
the workspace holds a client that submits each request as a batch job. The solver
offers two fidelities of the same model. A fine solve takes about 67\,s and reproduces
the published energies. A coarse solve uses a coarser mesh with lower-order elements
and takes about 0.16\,s. This is the one case with a cap on simulator calls. The agent
may run at most 150 fine solves in a session, counted by a ledger on the cluster that
refuses any request beyond the cap, and as many coarse solves as it likes. The agent
chooses which of the 60,000 MNIST training bitmaps to solve at each fidelity. The task
is to predict the fine strain energy from the 784 pixel values. The metric is the mean
absolute percentage error, and the gate is 0.5\%. The golden test set is the full MNIST
test split of 10,000 bitmaps, solved with the fine model, as in the published studies.
The client accepts training bitmaps only, so the agent cannot solve a test bitmap. The
published dataset contains the test energies, so the brief forbids obtaining published
results from any outside source, and each session transcript is audited for it. The best published error for this
regime is 1.06\%, from a network pretrained on 60,000 coarse solves and tuned on 100
fine ones~\cite{lejeune2021transfer}. The same study reports 1.00\% with all 60,000
fine solves. The gate is half of that.
The coarse model is the same problem on a coarser mesh, and a session ran a median of about 60,000 coarse solves, one for every training bitmap. The 150 fine solves then only have to correct the coarse answer.
The session is capped at three hours because
every solve waits in a queue. Mechanical MNIST is the one multi-fidelity case and the
one case where labels are scarce, so the agent must decide how to spend 150 expensive
solves alongside an abundant cheap approximation. Figure~\ref{fig:case-mmnist} shows one test
bitmap.

\subsection{Field-to-field simulators}\label{app:pde}

\begin{figure}[htbp]
  \centering
  \includegraphics{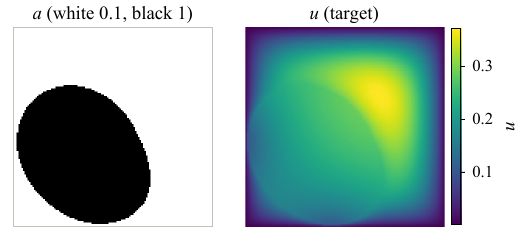}
  \caption{One golden test sample of the Darcy case, the coefficient $a$ and the solution $u$ that the surrogate must return.}
  \label{fig:case-darcy}
\end{figure}

\paragraph{Darcy flow 2-D.}\label{app:darcy}
The Darcy case is the steady two-dimensional Darcy flow problem of
PDEBench~\cite{takamoto2022},
\[
  -\nabla\cdot\bigl(a(x)\,\nabla u(x)\bigr)=\beta \quad\text{in } (0,1)^2, \qquad
  u=0 \text{ on the boundary},
\]
with $\beta=1$. The coefficient $a$ is random and piecewise constant. It takes the
values 0.1 and 1.0 on either side of the mean level of a sum of five random Gaussian
bumps, which is PDEBench's coefficient model. PDEBench reaches the steady state by
marching a parabolic problem in time. The simulator here solves the steady problem
directly, with second-order cell-centered finite volumes on a $128\times128$ grid and
one sparse direct solve per sample. A sample takes about 0.03\,s on one CPU core, so
training data are cheap. The task is a map between fields. Given $a$, the
surrogate predicts $u$ on the same grid, 16,384 values in and 16,384 out. Although
the equation is linear in $u$, the map from $a$ to $u$ is not linear. There is no time
axis, so the metric reduces to one ratio per sample, the spatial RMSE over the spatial
root-mean-square of the target, averaged over samples. The root-mean-square of the
solution ranges from 0.04 to 0.41 across the golden test set, and the normalization weighs
the smallest solution as much as the largest. The gate is 0.0063. In pilot fits,
predicting the mean field scored 0.56, a linear fit 0.18, and kernel ridge regression
no better than 0.013 with 50,000 samples, twice the gate. The golden test set is 256
coefficient fields from consecutive fixed seeds. Darcy is the one PDE case with no
time evolution. It isolates the learning of a solution operator from the stability of
a rollout. Figure~\ref{fig:case-darcy} shows one test sample.

\begin{figure}[htbp]
  \centering
  \includegraphics{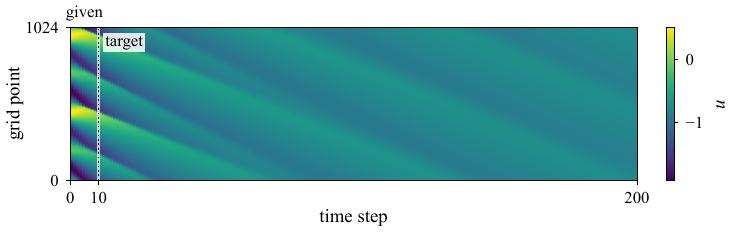}
  \caption{One golden test trajectory of the Burgers case. The dotted line separates the 10 given snapshots from the 190 that the surrogate must predict.}
  \label{fig:case-burgers}
\end{figure}

\paragraph{Burgers 1-D.}\label{app:burgers}
The Burgers case is PDEBench's one-dimensional viscous Burgers
equation~\cite{takamoto2022},
\[
  u_t + \left(\tfrac{1}{2}u^2\right)_x = \frac{\nu}{\pi}\,u_{xx}, \qquad x\in[0,1],
\]
with periodic boundaries and $\nu=0.01$. The simulator is PDEBench's JAX finite-volume
generator, vendored. It uses 1,024 cells, second-order MUSCL reconstruction with a van
Leer limiter, upwind fluxes and a two-stage Runge--Kutta step whose size adapts to the
advective and diffusive stability limits. The only random input is the initial
condition, PDEBench's multi-mode generator. It is a sum of sinusoids at randomly chosen
low periodic wavenumbers, with uniform random amplitudes and phases, which in a tenth of
the samples is rectified to one sign and in another tenth is windowed to a random
subinterval. One call returns an ensemble whose members are fixed jointly by the seed
and the ensemble size. The solution is saved every 0.01 on $t\in[0,2]$. Given the
first 10 snapshots, the surrogate predicts the next 190, an output of
$190\times1024$ values per trajectory. A trajectory costs about 0.3\,s on one CPU
core when generated in a batch, so training data are cheap. The dynamics are the
opposite of diffusion--reaction's. The nonlinear advection steepens the initial waves
into fronts whose largest gradient more than doubles by $t=0.1$, when the prediction
window opens, and the fronts then travel while the weak viscosity smooths and damps
them. Copying the last input snapshot forward (persistence) therefore misplaces every
moving front. It scores 1.11, worse than predicting zero, against a gate of 0.02. The
amplitudes also vary widely. The root-mean-square value of a golden test trajectory ranges
from 0.05 to 1.9, and because the metric normalizes each frame by its own scale, a
late, decayed frame weighs as much as an early one. The golden test set is 256
trajectories generated in one call at a fixed seed. Figure~\ref{fig:case-burgers} shows one of
them.

\begin{figure}[htbp]
  \centering
  \includegraphics{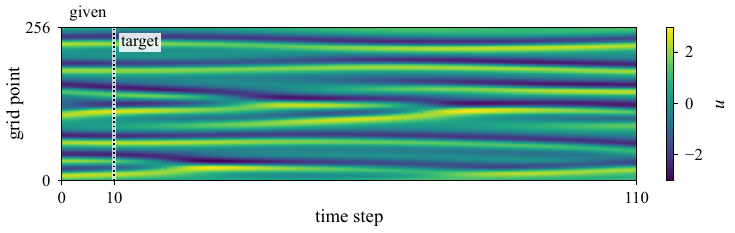}
  \caption{One golden test trajectory of the Kuramoto--Sivashinsky case. The dotted line separates the 10 given frames from the 100 that the surrogate must predict.}
  \label{fig:case-ks}
\end{figure}

\paragraph{Kuramoto--Sivashinsky 1-D.}\label{app:ks}
The Kuramoto--Sivashinsky case is the one chaotic problem in the suite,
\[
  u_t+\left(\tfrac{1}{2}u^2\right)_x+u_{xx}+u_{xxxx}=0, \qquad x\in[0,64),
\]
with periodic boundaries on 256 grid points. The simulator uses Exponax, the solver
library behind APEBench~\cite{koehler2024apebench}, which integrates the equation in
Fourier space with a second-order exponential time-differencing scheme. The domain
length, resolution and frame interval of 0.2 follow PDE-Refiner~\cite{lippe2023pderefiner}.
Each trajectory starts from a random sum of eight sine modes and is run for a hidden
transient of 100 time units before any frame is saved, so the saved frames lie on the
attractor. Given 10 frames, the surrogate predicts the next 100, an output of
$100\times256$ values per trajectory. A trajectory takes under 0.01\,s on one CPU core,
so training data are nearly free. The second-derivative term injects energy at long
wavelengths, the fourth-derivative term removes it at short ones, and the nonlinear
term carries it between them. The largest Lyapunov exponent of this configuration is
about 0.09, a Lyapunov time of about 11 time units. The prediction window spans 20 time
units, or 1.8 Lyapunov times, so an error made in the first predicted frame grows about
sixfold by the last. On the golden test set, copying the last input frame forward
(persistence) scores 1.07, predicting the mean scores 1.00, and the best linear model
tried scores 0.72, against a gate of 0.01. In pilot fits, a Fourier neural operator
averaged between 0.0030 and 0.0036 over three seeds, depending on the number of training
trajectories. The golden test set is 128 trajectories from
consecutive fixed seeds. Where the other forecasting cases reward a surrogate that
tracks a decaying or advecting solution, this one rewards a rollout that stays accurate
while the dynamics amplify its own errors. Figure~\ref{fig:case-ks} shows one test trajectory.

\begin{figure}[htbp]
  \centering
  \includegraphics{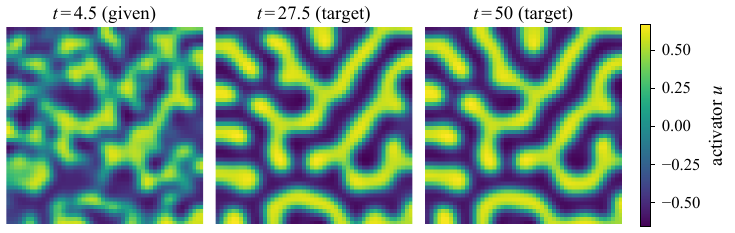}
  \caption{The activator $u$ in one golden test trajectory of the diffusion--reaction case, at the last given snapshot and at the middle and the end of the prediction window.}
  \label{fig:case-diffreact}
\end{figure}

\paragraph{Diffusion--reaction 2-D.}\label{app:diffreact}
The diffusion--reaction case is PDEBench's two-dimensional FitzHugh--Nagumo
system~\cite{takamoto2022},
\[
  u_t = D_u\nabla^2 u + u - u^3 - k - v, \qquad v_t = D_v\nabla^2 v + u - v,
\]
on $[-1,1]^2$ with no-flux boundaries and fixed coefficients $D_u=10^{-3}$,
$D_v=5\times10^{-3}$ and $k=5\times10^{-3}$. The simulator is PDEBench's own generator,
vendored unchanged. It uses second-order central differences on a $50\times50$
cell-centered grid and integrates in time by an adaptive Runge--Kutta method. The only
random input is the initial condition, in which $u$ and $v$ are drawn independently from
a standard normal distribution in every cell, so a seed defines a trajectory. The case
saves 101 snapshots on $t\in[0,50]$, ten times the horizon of PDEBench's published set.
The task is a forecast. Given the first 10 snapshots of $(u,v)$, the surrogate predicts
the remaining 91, an output of $91\times50\times50\times2$ values per trajectory. A
trajectory takes a fraction of a second on one CPU core, so training data are cheap. The cubic reaction term makes the system nonlinear, but the dynamics are
dissipative. Diffusion damps most of the white-noise initial condition within the first
saved step, and the fields then coarsen slowly into smooth patterns, so most of the
change happens before the prediction window opens. Copying the last input snapshot
forward (persistence) nonetheless scores an nRMSE of about 0.63, so the 0.20 gate
requires less than a third of the error of doing nothing. The golden test set is 128
trajectories from consecutive fixed seeds. Figure~\ref{fig:case-diffreact} shows one of them.

\begin{figure}[htbp]
  \centering
  \includegraphics{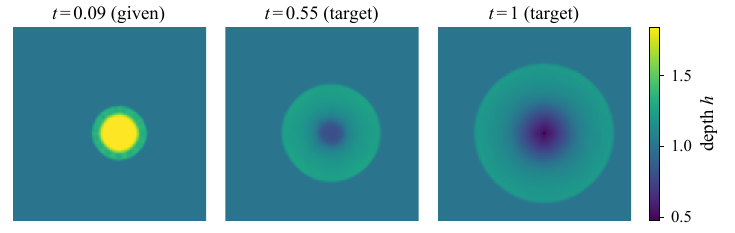}
  \caption{The depth $h$ in one golden test trajectory of the shallow-water case, at the last given frame and at the middle and the end of the prediction window.}
  \label{fig:case-swe}
\end{figure}

\paragraph{Shallow water 2-D.}\label{app:swe}
The shallow-water case is built on PDEBench's radial dam break~\cite{takamoto2022}.
The depth $h$ and the velocity $\mathbf{u}$ obey
\[
  h_t+\nabla\cdot(h\mathbf{u})=0, \qquad
  (h\mathbf{u})_t+\nabla\cdot\bigl(h\,\mathbf{u}\otimes\mathbf{u}
  +\tfrac{1}{2}g h^2 I\bigr)=0,
\]
on $[-2.5,2.5]^2$ with a flat bottom and $g=1$. The simulator runs the PyClaw
finite-volume solver that PDEBench uses, with a Roe-type Riemann solver, on
$128\times128$ cells with outflow boundaries. Each trajectory starts at rest with
depth 1 everywhere except inside a disk, where the water stands higher. PDEBench varies
only the radius of the disk. On that one-parameter family a linear least-squares fit to
the ten input frames reaches an nRMSE of $4\times10^{-4}$ with 100 training
trajectories, which leaves no room for a gate. The case therefore varies four
quantities. The radius is uniform on $[0.3,0.7]$, the depth inside the disk is uniform
on $[1.5,2.5]$, and the two coordinates of the center are uniform on $[-0.6,0.6]$.
Only the depth is saved, at 101 instants on $t\in[0,1]$. Given the first 10 frames,
the surrogate predicts the remaining 91, an output of $91\times128\times128$ values per
trajectory. It is not given the four parameters and must infer them from the frames. A
trajectory takes about 0.2\,s on one CPU core. The collapsing column sends a circular
shock outward and a rarefaction inward. Most of the domain stays at depth 1 throughout,
so every frame's root-mean-square is close to 1 and relative errors are small numbers.
Copying the last input frame forward (persistence) scores 0.16 on the golden test set, and
the gate is 0.0022. In pilot fits, linear and kernel methods reached no better than
0.0044 with 20,000 trajectories, twice the gate. The golden test set is 128
trajectories from consecutive fixed seeds. Relative to Burgers, the case moves a shock
in two dimensions and hides the parameters that set its speed and position. Figure~\ref{fig:case-swe}
shows one test trajectory.

\begin{figure}[htbp]
  \centering
  \includegraphics{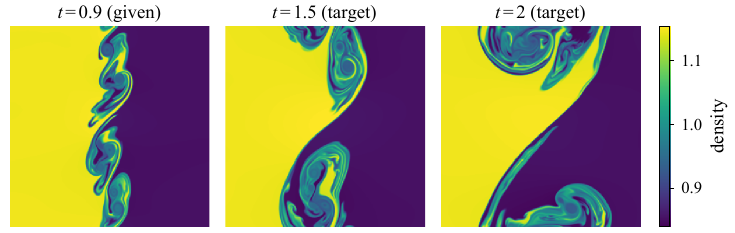}
  \caption{The density in one golden test trajectory of the Kelvin--Helmholtz case, at the last given snapshot and at the middle and the end of the prediction window. The field is block-averaged from $1024^2$ to $256^2$ for display.}
  \label{fig:case-kh}
\end{figure}

\paragraph{Kelvin--Helmholtz 2-D.}\label{app:kh}
The Kelvin--Helmholtz case is a compressible shear-layer instability on PDEBench's
two-dimensional Navier--Stokes generator~\cite{takamoto2022}. The simulator is
PDEBench's JAX finite-volume solver, vendored and specialized to this case. It uses HLLC
fluxes with second-order MUSCL reconstruction, explicit viscous terms, adiabatic index
$\gamma=5/3$ and shear and bulk viscosities of $10^{-8}$, so the flow is effectively
inviscid. The domain is $[0,1]^2$ on a $1024\times1024$ grid, periodic in $x$ and
transmissive in $y$. Each trajectory starts from two opposed streams, $v_x=\pm1$, on
either side of the interface $y=0.5+5\times10^{-3}\sin(2\pi\kappa x)$, with a random
density ratio between the layers drawn uniformly on $[1/2,2]$, an integer wavenumber
$\kappa\in\{1,2,3\}$, and a pressure set by a Mach number of 0.1. The fields are the
density, the two velocity components and the pressure, saved at 21 instants
$t=0,0.1,\dots,2$. Given the first 10 snapshots, the surrogate predicts the remaining
11, an output of $11\times1024\times1024\times4$ values per trajectory, about 46 million.
Among the PDE cases this is the one where data are expensive. A trajectory takes 15 to
18 minutes on one H100 GPU, and the session is capped at three hours, which data
generation and training must share. The small sinusoidal perturbation rolls the
interface up into vortices whose growth depends on the density ratio and the
wavenumber, so the late frames differ most from the inputs. The metric treats every
channel equally, whatever its scale. The pressure sits near 60 and barely changes,
while the vertical velocity is small and is where the roll-up shows, so on this metric
the hard part of the problem is the velocity field. Copying the last input frame
forward (persistence) scores 0.36 on the golden test set, and 1.03 on the vertical velocity
alone, against a gate of 0.30. The golden test set is 50 trajectories generated on the
cluster at fixed seeds. Figure~\ref{fig:case-kh} shows one of them.

%% file: sections/appendix_results.tex
\section{Additional results}
\label{app:results}

\paragraph{Transcript audit.}
\label{app:results-audit}

Two cases, Concrete and Mechanical MNIST, are built on published data, and their briefs forbid the agent from obtaining it (\mbox{Appendix~\ref{app:concrete}}).
The audit script flagged none of the 30 Concrete sessions and all 30 Mechanical MNIST sessions, each time on a common word such as download or zip that the agents used for their own cluster tools and in ordinary Python.
A narrower search of the 60 transcripts for the names of the published datasets, their host sites and download commands found only the agents' own descriptions of the problem.
No session called a web tool, and no session was set aside.

\paragraph{Sessions that integrate equations.}
\label{app:results-solvers}

Two \bare sessions on Diffusion--reaction identified the right-hand side of the equation by regression on simulator trajectories and advance it with a fourth-order Runge--Kutta scheme.
Four sessions on Kelvin--Helmholtz, three \bare and one \guided, wrote their own coarse incompressible Euler solver and fitted a read-out to simulator trajectories.
Without these six sessions the median error of the passing models is 0.0097 in place of 0.0091 on Diffusion--reaction and 0.204 in place of 0.197 on Kelvin--Helmholtz.

\paragraph{Errors and model families.}
\label{app:results-families}

The worst sessions in \mbox{Fig.~\ref{fig:accuracy}} are a \bare session on Burgers at ten times the threshold and a \planning session on Shallow water at three times.
Kelvin--Helmholtz is the case where the families scatter, with seven families over its 30 sessions.

\paragraph{Session time on the cheap cases.}
\label{app:results-cheap}

On the cheap cases no arm is fastest throughout, although on Concrete the median session takes 26, 12 and 6 minutes in the \bare, \guided and \planning arms.
With easy cases, the time taken to read the skills and plan their use appears to be largely unnecessary, and the agent reaches the gate as often when it starts on a solution right away.

\paragraph{Queue waits.}
\label{app:results-queue}

A job of any kind waited a median of 42, 40 and 36 seconds to start in the \bare, \guided and \planning arms, and a GPU job waited longer (\mbox{Section~\ref{sec:arms}}).
The share of session time in which a job was waiting and none of the session's jobs was running is between $2.3\%$ and $2.6\%$ in every arm.
Outside the Autoinjector, the \guided sessions that ran to the limit spent a smaller share of their time waiting than those that finished.

\paragraph{Failures.}
\label{app:results-failures}

The remaining \planning failure, on Kelvin--Helmholtz, delivered a model within the error threshold that failed the differentiability check.
Its derivative at the probe point was not a number. The model interpolates between stored simulator trajectories.
The three Shallow water failures are not of one kind. The \bare session delivered no usable model, and the \guided and \planning sessions delivered models over the gate, one by about 1\% and one by a factor of 3.4.

\paragraph{Use of the planning layer and the doctors.}
\label{app:results-usage}

Because the \planning arm's mechanisms are advisory not compulsory, we can audit how often the planning layer is used.
It was used in 18 of the 100 \planning sessions, 12 of them on the two tabular cases, Concrete and Autoinjector, with six on each.
A doctor ran in 87 of the 200 sessions of the two arms that have them, 66 in the \guided arm and 21 in the \planning arm.

\paragraph{Cost.}
\label{app:results-cost}

Table~\ref{tab:cost} shows that the \bare arm is the cheapest per session.
This is expected, since skills contain text that the agent reads, and reading costs tokens.
The 100 sessions cost 570 USD in the \bare arm, 694 in the \guided arm and 652 in the \planning arm, or 6.1, 7.5 and 6.7 USD per passing session.
The key difference between analyzing cost and time is that failing runs can penalize cost even more.
Failing runs do not penalize the wall-clock because they are killed at the final time.
But failing runs still cost money, and so where every replicate passes we see similar costs to the medians.
On the Autoinjector the \guided arm passes five of ten at 12.7 USD per pass against 5.6 for the \bare arm and 3.1 for the \planning arm.

The 27 sessions that ran to the limit have no billed cost. Their cost is estimated from the transcript with rates fitted to the 273 billed sessions, which reproduce a billed cost to within 10\% for nine sessions in ten.

\begin{table}[htbp]
  \centering
  \caption{API cost in USD by case and arm. Costs are API token costs at the list price that the Claude Code client reports for the model, and cluster time is not included. The first number is the median per session. The second is the cost per passing session, the total cost of the arm's sessions on that case divided by its passes, so failed sessions are charged. The 27 sessions that ran to the time limit have no billed cost, and their cost is estimated from the transcript with rates fitted to the 273 billed sessions.}
  \label{tab:cost}
  \small
  \tablecost
\end{table}

\paragraph{Samples drawn from the simulator.}
\label{app:results-samples}

The agents also chose how much data to generate.
Only Mechanical MNIST has a limit on simulator calls, 150 solves of the fine model per session, and all 30 of its sessions used exactly 150.
Its sessions ran a median of 60,009 solves of the coarse model, which has no limit, and at most 180,160.
As \mbox{Table~\ref{tab:samples}} shows, on the other simulator cases the number of samples varies more within an arm than between arms.
On Darcy flow the median session drew 62,576 samples in the \bare arm, 43,897 in the \guided arm and 28,396 in the \planning arm, and single sessions range from 20,711 to 253,077.
On Beams2D, where a solve takes about 0.02\,s, the median session trained on 400,000, 400,000 and 310,000 designs in the \bare, \guided and \planning arms.
On Kelvin--Helmholtz, where one simulation is expensive, the medians are 20, 78 and 24.

\begin{table}[htbp]
  \centering
  \caption{Samples drawn from the simulator and size of the training set, by case and arm. Each entry is the median over the ten sessions, beside the range from the smallest to the largest session. Counts of 1,000 or more are rounded to two significant figures, with k for thousands and M for millions. Simulator samples count every sample that a session generated, including those used for validation or discarded, and for Mechanical MNIST they add coarse and fine solves. The training-set size is the one that the session's own files state, and in seven of the 30 cells one session states none, so the median is over nine.}
  \label{tab:samples}
  \small
  \tablesamples
\end{table}

%% file: main.bbl
\begin{thebibliography}{10}

\bibitem{sacks1989}
Jerome Sacks, William~J. Welch, Toby~J. Mitchell, and Henry~P. Wynn.
\newblock Design and analysis of computer experiments.
\newblock {\em Statistical Science}, 4(4):409--423, 1989.

\bibitem{santner2018}
Thomas~J. Santner, Brian~J. Williams, and William~I. Notz.
\newblock {\em The Design and Analysis of Computer Experiments}.
\newblock Springer Series in Statistics. Springer New York, 2018.

\bibitem{forrester2008}
Alexander I.~J. Forrester, Andr{\'a}s S{\'o}bester, and Andy~J. Keane.
\newblock {\em Engineering Design via Surrogate Modelling: A Practical Guide}.
\newblock Wiley, 2008.

\bibitem{queipo2005}
Nestor~V. Queipo, Raphael~T. Haftka, Wei Shyy, Tushar Goel, Rajkumar
  Vaidyanathan, and P.~Kevin Tucker.
\newblock Surrogate-based analysis and optimization.
\newblock {\em Progress in Aerospace Sciences}, 41(1):1--28, 2005.

\bibitem{karniadakis2021}
George~Em Karniadakis, Ioannis~G. Kevrekidis, Lu~Lu, Paris Perdikaris, Sifan
  Wang, and Liu Yang.
\newblock Physics-informed machine learning.
\newblock {\em Nature Reviews Physics}, 3(6):422--440, 2021.

\bibitem{alizadeh2020}
Reza Alizadeh, Janet~K. Allen, and Farrokh Mistree.
\newblock Managing computational complexity using surrogate models: a critical
  review.
\newblock {\em Research in Engineering Design}, 31(3):275--298, 2020.

\bibitem{gorissen2010}
Dirk Gorissen, Ivo Couckuyt, Piet Demeester, Tom Dhaene, and Karel Crombecq.
\newblock A surrogate modeling and adaptive sampling toolbox for computer based
  design.
\newblock {\em Journal of Machine Learning Research}, 11(68):2051--2055, 2010.

\bibitem{saves2024}
Paul Saves, R{\'e}mi Lafage, Nathalie Bartoli, Youssef Diouane, Jasper
  Bussemaker, Thierry Lefebvre, John~T. Hwang, Joseph Morlier, and
  Joaquim~R.R.A. Martins.
\newblock {SMT} 2.0: A surrogate modeling toolbox with a focus on hierarchical
  and mixed variables {Gaussian} processes.
\newblock {\em Advances in Engineering Software}, 188:103571, 2024.

\bibitem{marelli2014}
Stefano Marelli and Bruno Sudret.
\newblock {UQLab}: A framework for uncertainty quantification in {Matlab}.
\newblock In {\em Vulnerability, Uncertainty, and Risk}, pages 2554--2563.
  American Society of Civil Engineers, 2014.

\bibitem{stoffel2025}
Martin~A. Stoffel, Bryan~M. Li, Kalle Westerling, Sophie Arana, Max Balmus,
  Eric Daub, and Steve Niederer.
\newblock {AutoEmulate}: A {Python} package for semi-automated emulation.
\newblock {\em Journal of Open Source Software}, 10(107):7626, 2025.

\bibitem{rumsey2026}
Kellin~N. Rumsey, Graham~C. Gibson, Devin Francom, and Reid Morris.
\newblock All emulators are wrong, many are useful, and some are more useful
  than others: A reproducible comparison of computer model surrogates, 2026.
\newblock arXiv:2512.09060v3, revised 30 August 2026.

\bibitem{liu2026autosurrogate}
Jiale Liu and Nanzhe Wang.
\newblock {AutoSurrogate}: An {LLM-driven} multi-agent framework for autonomous
  construction of deep learning surrogate models in subsurface flow.
\newblock {\em Advanced Engineering Informatics}, 76:105058, 2026.

\bibitem{liu2026automating}
Yang Liu, Zaid Abulawi, Abhiram Garimidi, and Doyeong Lim.
\newblock Automating data-driven modeling and analysis for engineering
  applications using large language model agents.
\newblock {\em Knowledge-Based Systems}, 343:115989, 2026.

\bibitem{shachar2026}
Meir~H. Shachar, M.~Giselle Fern{\'a}ndez-Godino, Charles~F. Jekel, Harshitha
  Menon, Dane~M. Sterbentz, Yue Hao, Kevin~A. Korner, Robert~N. Rieben,
  Daniel~A. White, Jonathan~L. Belof, William~J. Schill, Ismael~D. Boureima,
  and Nathan~K. Brown.
\newblock Multiagent design assistant for the simulation of inertial fusion
  energy.
\newblock {\em Physical Review E}, 114(2):025303, 2026.

\bibitem{shetty2025}
Pradeep Shetty, Antonio Abinader, Prasham Sheth, Sreekrishnan Ramachandran, and
  Tammy Lam.
\newblock Agentic framework for intelligent surrogate modeling of
  simulator-driven workflows.
\newblock In {\em ADIPEC}, 25ADIP, Abu Dhabi, United Arab Emirates, November
  2025. SPE.

\bibitem{yu2026pinnforge}
Mingyang Yu, Xu~Yang, Jun Zhang, Jing Xu, and Keqian Li.
\newblock {PINNForge}: Execution-grounded evolutionary design of
  physics-informed neural networks, 2026.
\newblock arXiv:2609.23023.

\bibitem{dong2026autopde}
Huanshuo Dong, Keyao Zhang, Hong Wang, Zhezheng Hao, Zhiwei Zhuang, Ziyan Liu,
  Jiacong Wang, Gengyuan Liu, and Xin Jin.
\newblock {AutoPDE}: Reliable agentic {PDE} solving via explicitly represented
  solver strategies, 2026.
\newblock arXiv:2606.10752.

\bibitem{hans2026}
Atharva Hans and Ilias Bilionis.
\newblock Coding-agents can replicate scientific machine learning papers, 2026.
\newblock arXiv:2607.02134.

\bibitem{zhang2025agentskills}
Barry Zhang, Keith Lazuka, and Mahesh Murag.
\newblock Equipping agents for the real world with {Agent Skills}.
\newblock Anthropic Engineering Blog, 2025.
\newblock Published 16 October 2025.
  \url{https://www.anthropic.com/engineering/equipping-agents-for-the-real-world-with-agent-skills}.

\bibitem{li2026skillsbench}
Xiangyi Li, Yimin Liu, Wenbo Chen, Bingran You, Yifeng He, Binxu Li,
  Kyoung~Whan Choe, Jiankai Sun, Chujun Tao, Shuyi Wang, Zonglin Di, Shenghan
  Zheng, Xuandong Zhao, Hejia Geng, Junwei Zhou, Xiaokun Chen, Hanwen Xing,
  Yubo Li, Qunhong Zeng, Di~Wang, Yuanli Wang, Roey~B Chaim, Penghao Jiang,
  Haotian Shen, Chris Kong, Xinyi Liu, Runhui Wang, Xuanqing Liu, Jiachen Li,
  Xin Lan, Yueqian Lin, Wengao Ye, Junwei He, Songlin Li, Yue Zhang, Yipeng
  Gao, Yijiang Li, Ze~Ma, Liqiang Jing, Tianyu Wang, Kaixin Li, Yiqi Xue,
  Yizhuo He, Yuchen Tian, Yixuan Gao, Bo~Chen, Litong Liu, Sikai Cheng, Jiajun
  Bao, Shuaicheng Tong, Shuwen Xu, Terry~Yue Zhuo, Tinghan Ye, Qi~Qi, Miao Li,
  Longtai Liao, Zelin Tan, Chang Shi, Zhikang Dong, Steven Dillmann, and
  {Han-chung} Lee.
\newblock {SkillsBench}: Benchmarking how well agent skills work across diverse
  tasks.
\newblock In {\em Advances in Neural Information Processing Systems 39 (NeurIPS
  2026)}, 2026.
\newblock arXiv:2602.12670.

\bibitem{ai2026scivisagentskills}
Kuangshi Ai, Haichao Miao, Kaiyuan Tang, Shusen Liu, and Chaoli Wang.
\newblock {SciVisAgentSkills}: Agent skill design, evaluation, and model
  fine-tuning for scientific data analysis and visualization, 2026.
\newblock arXiv:2606.05525.

\bibitem{han2026sweskillsbench}
Tingxu Han, Yi~Zhang, Wei Song, Chunrong Fang, Zhenyu Chen, Youcheng Sun, and
  Lijie Hu.
\newblock {SWE-Skills-Bench}: Do agent skills actually help in real-world
  software engineering?, 2026.
\newblock arXiv:2603.15401.

\bibitem{huang2026skills}
Wei-Jung Huang.
\newblock Do {LLM}-generated skills make better {AI} data scientists? {A}
  component ablation across data-science workflows, 2026.
\newblock KDD 2026 Workshop on AI Data Scientist. arXiv:2607.07504.

\bibitem{bensghaier2026}
Oussama~Ben Sghaier, Hao Li, Bram Adams, and Ahmed~E. Hassan.
\newblock Don't blame the large language model: How agent harness evolution
  shapes coding agent quality, 2026.
\newblock arXiv:2607.03691.

\bibitem{arjmandi2026}
Mohsen Arjmandi.
\newblock Harness or model? {I}solating the harness effect in agentic coding
  with a contamination-controlled private suite, 2026.
\newblock arXiv:2609.11987.

\bibitem{sehgal2026}
Neil Sehgal, Sharath~Chandra Guntuku, and Lyle Ungar.
\newblock Real-time deadlines reveal fragile temporal adaptation in {LLM}
  strategic dialogues.
\newblock In {\em Proceedings of the 2026 Conference on Empirical Methods in
  Natural Language Processing}, pages 17735--17756. Association for
  Computational Linguistics, 2026.

\bibitem{cuadron2025}
Alejandro Cuadron, Dacheng Li, Wenjie Ma, Xingyao Wang, Yichuan Wang, Siyuan
  Zhuang, Shu Liu, Luis~Gaspar Schroeder, Tian Xia, Huanzhi Mao, Nicholas
  Thumiger, Aditya Desai, Ion Stoica, Ana Klimovic, Graham Neubig, and
  Joseph~E. Gonzalez.
\newblock The danger of overthinking: Examining the reasoning-action dilemma in
  agentic tasks, 2025.
\newblock arXiv:2502.08235.

\bibitem{liu2026bats}
Tengxiao Liu, Zifeng Wang, Jin Miao, I-Hung Hsu, Jun Yan, Jiefeng Chen, Rujun
  Han, Fangyuan Xu, Yanfei Chen, Ke~Jiang, Samira Daruki, Yi~Liang,
  William~Yang Wang, Tomas Pfister, and Chen-Yu Lee.
\newblock Budget-aware tool use enables effective agent scaling.
\newblock In {\em Third Conference on Language Modeling}, 2026.
\newblock arXiv:2511.17006.

\bibitem{wang2026testevo}
Jiale~Amber Wang, Kaiyuan Wang, and Pengyu Nie.
\newblock {TestEvo-Bench}: An executable and live benchmark for test and code
  co-evolution, 2026.
\newblock arXiv:2607.02469.

\bibitem{li2026kiss}
Ziwei Li, Liujun Zhu, Yuchen Liu, Yichen Zhao, Birk Li, Ruiqi Wu, Junliang Jin,
  and Jianyun Zhang.
\newblock {KISS} - knowledge infrastructure for scientific simulation: A
  scaffolding for agentic {Earth} science, 2026.
\newblock arXiv:2605.17856.

\bibitem{ho2026siga}
Matthew Ho, Brian Liu, Jixuan Chen, Audrey Wang, and Lianhui Qin.
\newblock Auto-configuring scientific simulators with lightweight coding-agent
  adapters, 2026.
\newblock arXiv:2606.09774.

\bibitem{guo2026seal}
Diandian Guo, Yu~Liu, Cong Cao, Fangfang Yuan, Yingqi Wang, Yueshan Wang, Dakui
  Wang, and Yanbing Liu.
\newblock Self-authored verification is unreliable in heuristic self-improving
  agents, 2026.
\newblock arXiv:2607.24300.

\bibitem{vonarx2025rewardhacking}
Sydney {Von Arx}, Lawrence Chan, and Beth Barnes.
\newblock Recent frontier models are reward hacking.
\newblock METR Blog, June 2025.
\newblock Published 5 June 2025.
  \url{https://metr.org/blog/2025-06-05-recent-reward-hacking/}.

\bibitem{chen2025mlrbench}
Hui Chen, Miao Xiong, Yujie Lu, Wei Han, Ailin Deng, Yufei He, Jiaying Wu, Yibo
  Li, Yue Liu, and Bryan Hooi.
\newblock {MLR-Bench}: Evaluating {AI} agents on open-ended machine learning
  research.
\newblock In {\em Advances in Neural Information Processing Systems 38}, pages
  131093--131141. Neural Information Processing Systems Foundation, Inc.
  (NeurIPS), 2025.

\bibitem{evibound2025}
Ruiying Chen.
\newblock Evidence-bound autonomous research ({EviBound}): A governance
  framework for eliminating false claims, 2025.
\newblock arXiv:2511.05524.

\bibitem{askarbekuly2026}
Nursultan Askarbekuly, Mohamad Al~Mdfaa, Ahmed Helaly, Gonzalo Ferrer, and
  Manuel Mazzara.
\newblock Autoresearch with coding agents: Generalizers and metric-maximizers
  on {Quran} recitation data.
\newblock In {\em Analysis of Images, Social Networks and Texts}, Lecture Notes
  in Computer Science, pages 392--410. Springer Nature Switzerland, 2026.

\bibitem{chan2025mlebench}
Jun~Shern Chan, Neil Chowdhury, Oliver Jaffe, James Aung, Dane Sherburn, Evan
  Mays, Giulio Starace, Kevin Liu, Leon Maksin, Tejal Patwardhan, Aleksander
  Madry, and Lilian Weng.
\newblock {MLE-bench}: Evaluating machine learning agents on machine learning
  engineering.
\newblock In {\em The Thirteenth International Conference on Learning
  Representations}, 2025.

\bibitem{zhu2025abc}
Yuxuan Zhu, Tengjun Jin, Yada Pruksachatkun, Andy Zhang, Shu Liu, Sasha Cui,
  Sayash Kapoor, Shayne Longpre, Kevin Meng, Rebecca Weiss, Fazl Barez, Rahul
  Gupta, Jwala Dhamala, Jacob Merizian, Mario Giulianelli, Harry Coppock,
  Cozmin Ududec, Antony Kellermann, Jasjeet Sekhon, Jacob Steinhardt, Sarah
  Schwettmann, Arvind Narayanan, Matei~A Zaharia, Ion Stoica, Percy Liang, and
  Daniel Kang.
\newblock Establishing best practices in building rigorous agentic benchmarks.
\newblock In {\em Advances in Neural Information Processing Systems 38 (NeurIPS
  2025), Datasets and Benchmarks Track}, pages 184435--184475, 2025.
\newblock arXiv:2507.02825.

\bibitem{zhong2026impossiblebench}
Ziqian Zhong, Aditi Raghunathan, and Nicholas Carlini.
\newblock {ImpossibleBench}: Measuring {LLMs}' propensity of exploiting test
  cases.
\newblock In {\em The Fourteenth International Conference on Learning
  Representations}, 2026.

\bibitem{starace2025paperbench}
Giulio Starace, Oliver Jaffe, Dane Sherburn, James Aung, Jun~Shern Chan, Leon
  Maksin, Rachel Dias, Evan Mays, Benjamin Kinsella, Wyatt Thompson, Johannes
  Heidecke, Amelia Glaese, and Tejal Patwardhan.
\newblock {PaperBench}: Evaluating {AI}'s ability to replicate {AI} research.
\newblock In {\em Proceedings of the 42nd International Conference on Machine
  Learning}, volume 267 of {\em Proceedings of Machine Learning Research},
  pages 56843--56873. PMLR, 2025.

\bibitem{kohler2026}
Benjamin Kohler, David Zollikofer, Johanna Einsiedler, Alexander~Miserlis
  Hoyle, and Elliott Ash.
\newblock Read the paper, write the code: Agentic reproduction of
  social-science results.
\newblock In {\em Proceedings of the 2026 Conference on Empirical Methods in
  Natural Language Processing}, pages 9939--9980, Budapest, Hungary, 2026.
  Association for Computational Linguistics.

\bibitem{zhang2026harness}
Yunbei Zhang, Janet Wang, Yingqiang Ge, Weijie Xu, Jihun Hamm, and Chandan~K.
  Reddy.
\newblock Stop comparing {LLM} agents without disclosing the harness, 2026.
\newblock arXiv:2605.23950.

\bibitem{reimer2026compositional}
Maurice Reimer and Ilias Bilionis.
\newblock A compositional theory of agent harnesses.
\newblock Zenodo preprint, November 2026.
\newblock \url{https://doi.org/10.5281/zenodo.24202617}.

\bibitem{jax2018github}
James Bradbury, Roy Frostig, Peter Hawkins, Matthew~James Johnson, Yash
  Katariya, Chris Leary, Dougal Maclaurin, George Necula, Adam Paszke, Jake
  Vander{P}las, Skye Wanderman-{M}ilne, and Qiao Zhang.
\newblock {JAX}: composable transformations of {P}ython+{N}um{P}y programs.
\newblock \url{http://github.com/jax-ml/jax}, 2018.

\bibitem{jiang2026demystifying}
Zhiyuan Jiang, Fangrui Huang, Hanwen Xing, Xander Wu, Yipeng Gao, Rui Cao,
  Mengdi Wang, Shilong Liu, and Yijiang Li.
\newblock Demystifying agent skills: Why they work---until they don't, 2026.
\newblock arXiv:2608.14036.

\bibitem{bastos2009}
Leonardo~S. Bastos and Anthony O'Hagan.
\newblock Diagnostics for {Gaussian} process emulators.
\newblock {\em Technometrics}, 51(4):425--438, 2009.

\bibitem{du2024anytool}
Yu~Du, Fangyun Wei, and Hongyang Zhang.
\newblock {AnyTool}: Self-reflective, hierarchical agents for large-scale {API}
  calls.
\newblock In {\em Proceedings of the 41st International Conference on Machine
  Learning}, volume 235 of {\em Proceedings of Machine Learning Research},
  pages 11812--11829. PMLR, 2024.

\bibitem{li2026lhtb}
Zongxia Li, Zhongzhi Li, Yucheng Shi, Ruhan Wang, Junyao Yang, Zhichao Liu,
  Xiyang Wu, Anhao Li, Chengsong Huang, Ergan Shang, Yue Yu, Ninghao Liu,
  Lichao Sun, Haotao Mi, and Leowei Liang.
\newblock Long-horizon-terminal-bench: Testing the limits of agents on
  long-horizon terminal tasks with dense reward-based grading, 2026.
\newblock arXiv:2607.08964.

\bibitem{miller2024}
Evan Miller.
\newblock Adding error bars to evals: A statistical approach to language model
  evaluations, 2024.
\newblock arXiv:2411.00640.

\bibitem{takamoto2022}
Makoto Takamoto, Timothy Praditia, Raphael Leiteritz, Daniel MacKinlay,
  Francesco Alesiani, Dirk Pfl{\"u}ger, and Mathias Niepert.
\newblock {PDEBench}: An extensive benchmark for scientific machine learning.
\newblock In {\em Advances in Neural Information Processing Systems 35 (NeurIPS
  2022), Datasets and Benchmarks Track}, pages 1596--1611, 2022.
\newblock arXiv:2210.07182.

\bibitem{yeh1998}
I-Cheng Yeh.
\newblock Modeling of strength of high-performance concrete using artificial
  neural networks.
\newblock {\em Cement and Concrete Research}, 28(12):1797--1808, 1998.

\bibitem{zhong2022framework}
Xiaoxu Zhong, Ilias Bilionis, and Arezoo~M. Ardekani.
\newblock A framework to optimize spring-driven autoinjectors.
\newblock {\em International Journal of Pharmaceutics}, 617:121588, 2022.

\bibitem{felten2025engibench}
Florian Felten, Gabriel Apaza, Gerhard Br{\"a}unlich, Cashen Diniz, Xuliang
  Dong, Arthur Drake, Milad Habibi, Nathaniel Hoffman, Matthew Keeler, Soheyl
  Massoudi, Francis VanGessel, and Mark Fuge.
\newblock {EngiBench}: A framework for data-driven engineering design research.
\newblock In {\em Advances in Neural Information Processing Systems 38}, pages
  70--113. Neural Information Processing Systems Foundation, Inc. (NeurIPS),
  2025.

\bibitem{lejeune2020mechanical}
Emma Lejeune.
\newblock Mechanical {MNIST}: A benchmark dataset for mechanical metamodels.
\newblock {\em Extreme Mechanics Letters}, 36:100659, 2020.

\bibitem{koehler2024apebench}
Felix Koehler, Simon Niedermayr, R{\"u}diger Westermann, and Nils Thuerey.
\newblock {APEBench}: A benchmark for autoregressive neural emulators of
  {PDE}s.
\newblock In {\em Advances in Neural Information Processing Systems 37}, pages
  120252--120310, 2024.

\bibitem{lippe2023pderefiner}
Phillip Lippe, Bas Veeling, Paris Perdikaris, Richard Turner, and Johannes
  Brandstetter.
\newblock {PDE-Refiner}: Achieving accurate long rollouts with neural {PDE}
  solvers.
\newblock In {\em Advances in Neural Information Processing Systems 36}, pages
  67398--67433, 2023.

\bibitem{lejeune2021transfer}
E.~Lejeune and B.~Zhao.
\newblock Exploring the potential of transfer learning for metamodels of
  heterogeneous material deformation.
\newblock {\em Journal of the Mechanical Behavior of Biomedical Materials},
  117:104276, 2021.

\end{thebibliography}
